\documentclass[preprint, 
superscriptaddress,
 amsmath,amssymb,
 aps, physrev,
]{revtex4-2}
\usepackage{float}
\usepackage{graphicx}
\usepackage{dcolumn}
\usepackage{bm}

\usepackage{subcaption}
\usepackage{xcolor}

\definecolor{petrol}{RGB}{0, 95, 106}

\usepackage{booktabs}
\begin{document}

\preprint{Growing Modular Networks}
\title{Modularity-preserving growth in neural networks}

\author{Sarah Götz}
\affiliation{
Kiel University, Faculty of Engineering, Department of Electrical and Information Engineering, Nanoelectronics, Kaiserstraße 2, 24143 Kiel, Germany
}
\author{Hermann Kohlstedt}%
\affiliation{
Kiel University, Faculty of Engineering, Department of Electrical and Information Engineering, Nanoelectronics, Kaiserstraße 2, 24143 Kiel, Germany
}
\affiliation{
Kiel Nano, Surface and Interface Science KiNSIS, Kiel University, Kiel, Germany
}
\author{Wilhelm Braun}
\email{wilhelm.braun@tf.uni-kiel.de} 
\affiliation{
Kiel University, Faculty of Engineering, Department of Electrical and Information Engineering, Nanoelectronics, Kaiserstraße 2, 24143 Kiel, Germany
}
\affiliation{University Medical Center Hamburg-Eppendorf, Institute of Computational Neuroscience, Hamburg, Germany}%

\date{\today}

\begin{abstract}
We numerically study two elementary biologically inspired models for growing neural networks, focusing on the interplay of spatial embedding, recurrent activity, external inputs and structural plasticity.
The first model is shown to maintain the modules set by its external input while it grows. We argue that this model, albeit capable of forming stable modules, cannot form hubs and therefore does not show statistical signatures of many empirical neural networks. The second model is designed to alleviate this problem, and we show that the degree distribution and the dependence of the clustering coefficient on degree exhibit power-law behavior.
Removing the growth mechanisms one at a time shows that each of them is needed for continued growth with stable modules. Finally, the presented models of neural network growth are discussed in the context of future energy-efficient computing architectures, emphasizing the potential of materials-based networks growing in response to external stimuli. Overall, our results indicate that empirically relevant network organization arises less from any single growth rule than from balancing activity-dependent expansion, functional recruitment of new neurons, and the selective formation of intermodular hub connections. 

\end{abstract}

\maketitle


\section{\label{sec:introduction}Introduction}

Before biological neural networks (BNNs) can perform their tasks in a living organism, they need to grow substantially~\cite{hiesinger_self-assembling_2021, birkoben_matter_2024, huttenlocher_morphometric_1990, sanes2019development, kaiser_changing_2020, Seung2012, kolb_development_1989, tierney_brain_2009, van_den_heuvel_neonatal_2015}.
Examples of growing neural networks are ubiquitous in nature, and include evolutionarily early organisms such as the cnidarian \textit{Hydra}, where network growth occurs throughout the animal's lifespan~\cite{noack_assembly_2025, keramidioti_new_2023}, the roundworm \textit{C. elegans}~\cite{ardiel_importance_2010, nicosia_phase_2013}, and mammals, including humans, where growth is mainly restricted to ontogenesis~\cite{hilgetag_natural_2022} (see, however~\cite{doludda_adult_2026}). The ability of the human brain to develop in phases of growth followed by pruning likely is a cornerstone of human intellectual capabilities~\cite{hensch_critical_2005, dehaene-lambertz_infancy_2015, birkoben_matter_2024}. Recently, it was also shown that performance in artificial neural networks (ANNs) benefits from growth processes~\cite{radhakrishnan_growing_2025, raghunathan_noracl_2026}. For example, learning in these growing networks finds local minima more easily and leads to networks that perform as well but are smaller, and therefore likely more energy-efficient, than their fixed-size counterparts~\cite{radhakrishnan_growing_2025}.

Thus, the question naturally arises which elementary theoretical mechanisms could underlie neural network growth. Given the huge diversity of BNNs, this is a formidable challenge. However, there are common principles present in most, if not all, growing BNNs. These include: 1.~spatial embedding of neurons in an ambient space of two or three dimensions, 2.~the presence of external inputs, 3.~synaptic plasticity changing the connectivity structure of the BNN, 4.~ongoing neural activity, 5.~pruning of weak connections, and 6.~the formation of preferentially connected subsets of neurons in the form of modules and hubs. In the present work, we are particularly interested in how these common elementary principles interact during development to produce networks that not only grow, but also maintain stable higher-order organization over time. We stress from the outset that in BNNs, many of the considered processes are regulated by genes and regulatory networks (for example described in~\cite{Emani2024}), which we do not model explicitly in this paper.

Models for growing networks, including biological and neural networks, have been studied extensively in the past~\cite{dorogovtsev_evolution_2002, kaiser_changing_2020, schroeter_emergence_2015}. Beginning with~\cite{barabasi_emergence_1999} and~\cite{watts_collective_1998}, power-law degree distributions, short path lengths, and high clustering coefficients became hallmarks of network science ~\cite{sporns_networks_2010,fornito2016fundamentals}. Subsequent work on modular growing networks reproduced hierarchical clustering functions~\cite{kim_modelling_2005}, and, by fixing the number of modules and hierarchical levels, generated power-law degree and module-size distributions~\cite{xuan_growth_2006}. Other work has explored networks consisting of entire growing modules~\cite{zhang2023emergent} and mechanisms for emergent modularity~\cite{krapivsky_emergent_2017}. Focusing more specifically on growing networks with variable neuron and module count and stimulus-driven dynamics, previous work has studied the co-emergence of functional and anatomical clusters in recurrent neural networks trained to perform a task~\cite{liu_growing_2023} and networks of spiking neurons with Hebbian and anti-Hebbian spike-timing dependent plasticity that can maintain learned modules for a long time after training when the plasticity rules are correctly combined~\cite{bergoin_emergence_2025}. The authors of ~\cite{bergoin_emergence_2025} do not preset module structure, but instead let it emerge and be maintained dynamically. Papers with a closer biological background have studied activity-dependent neuronal migration and neurite outgrowth leading to emergent modules~\cite{okujeni_self-organization_2019} and the self-organization of modular activity in immature cortical networks by means of a local-excitation/lateral-inhibition mechanism~\cite{mulholland_self-organization_2024}.

More generally, growth processes in BNNs are governed by both genetic regulation and environmental stimuli, reflecting the interplay between nature and nurture. To date, relatively few studies have explored neuronal growth as a paradigm for novel computing architectures~\cite{Katz2002OcularDominance}. This is partly attributable to our limited understanding of neuronal development and the unconventional concept of growing electronics~\cite{DeBello2017Spine, birkoben_matter_2024, radhakrishnan_growing_2025}. Which materials and physical mechanisms could enable growth in non-living matter, and what advantages might such systems offer over established computing architectures? The growth mechanisms investigated in the present study may provide valuable insights into these questions.
The remarkable structural development of the human brain illustrates the potential significance of ontogenetic processes for energy-efficient information processing and pattern recognition. From conception to approximately two years of postnatal age, the brain undergoes extensive neuronal proliferation, synaptogenesis, axonal elongation, and dendritic arborization~\cite{vandenHeuvel2015Cytoarchitectonics, dehaene-lambertz_infancy_2015, Lim2015AxonGrowth,Weiss2024Trajectories, Wu2026Connectome}.
Assuming a cumulative generation of approximately $172\times 10^{9}$ neurons and $1000$ synaptic connections per neuron, an illustrative estimate yields $172\times 10^{12}$ synaptic interconnections. The cumulative length of myelinated axons in the adult human brain is estimated at approximately $180000\,\text{km}$~\cite{Pakkenberg2003Aging}, increasing to approximately $850000\,\text{km}$  when dendritic structures are included ~\cite{Smirnova2023Organoid, Paredes2016Migration}. With this being said, the structural quantities to a developmental period of approximately $1000$ days yields the following illustrative effective formation rates: $\approx 2\times 10^{3}\,\text{neurons/s}, \approx 2\times 10^{6}\,\text{synapses/s}$ and a cumulative axonal elongation of about $2\,\frac{\text{m}}{\text{s}}$. These temporally averaged estimates do not capture the complex dynamics of neuronal development, including programmed cell death, structural remodeling, synaptic blooming, and pruning. Moreover, structural and functional maturation continues throughout adolescence and into early adulthood. These considerations illustrate that the functional architecture of the human brain emerges not through predetermined assembly but through dynamic, spatially distributed, and environmentally modulated growth, self-organization, and connectivity refinement. Such ontogenetic mechanisms may provide guiding principles for developing intrinsically growing, adaptive, and energy-efficient electronic information-processing systems~\cite{birkoben_matter_2024}.

At the same time, recent biological work suggests that the relevant connectivity structure in decentralized or diffuse nervous systems, such as those of cnidarians, may be neither purely continuous and local (meaning that all neurons are coupled depending on their physical distance without a hard cut-off) nor purely hard-wired and modular (meaning that there are rigid neuronal ensembles that do not overlap), but rather a combination of both. In the jellyfish \textit{Clytia hemisphaerica}, Weissbourd et al.\ compared models with purely continuous distance-dependent connectivity, purely structured subnetworks, and hybrid combinations of both, and found that network activity based on hybrid models fit the observed ensemble activity best~\cite{weissbourd_genetically_2021}. In these best-fit models, continuous connectivity was sparse and local, while structured connectivity was still required to reproduce the observed subassemblies and their flexible boundaries~\cite{weissbourd_genetically_2021}. This provides an important biological motivation for considering effective connectivity not as a single homogeneous object, but as the combination of a spatially local scaffold and a structured component that can grow depending on previously described factors such as activity and external stimuli and thus can also include non-local connections.

A second key idea motivating this work is that modules may not arise from a completely structureless state only after external stimulation begins. Instead, several studies suggest that modular structure has a form of pre-existence in intrinsic activity and weak latent or pre-determined organization~\cite{avitan_not-so-spontaneous_2022, mulholland_self-organization_2024, damicelli_topological_2019}. A recent perspective on spontaneous activity emphasizes that activity in sensory systems is not merely noise, but internally generated, highly structured, increasingly high-dimensional over development, and strongly related to behavior and internal state~\cite{avitan_not-so-spontaneous_2022}. Likewise, spontaneous activity in immature cortex already exhibits modular structure before eye opening, and this structure can arise through intracortical self-organization without requiring structured feedforward input~\cite{mulholland_self-organization_2024}. Closely related to this, Damicelli et al.\ showed that topological reinforcement drives networks toward stronger modular and small-world organization by amplifying weak initial ``proto-modules'' already present in the network~\cite{damicelli_topological_2019}. Together, these studies support the view that externally evoked modular structure is often built on top of an already structured intrinsic substrate.

These observations suggest that a realistic developmental model of growing neural networks should satisfy two requirements simultaneously. First, it should allow for a hybrid architecture combining sparse local connectivity with more structured connectivity. Second, it should allow modules to emerge from weak latent organization and ongoing recurrent dynamics, rather than assuming either fully predefined modules or a completely unstructured initial condition. This is particularly relevant if the goal is not only to obtain transient modularity, but to study how modular structure arises, what topological properties it acquires, and how it can remain stable while the network continues to grow.

Our approach is motivated precisely by this combination of ideas. We study networks embedded in two-dimensional Euclidean space (as mainly observed in cnidarians, but also relevant for modeling cortical sheets) for simplicity, and focus on the developmental interplay between local geometry, external stimuli, recurrent activity, plasticity, growth, and pruning. In particular, we aim to understand how a growing network can develop and maintain modularity while neuron number $N$ and the number of modules both remain variable, under additional constraints including the avoidance of a single dominating module and of silent newborn neurons. We also seek to understand the emerging network statistics. Existing models (for example also those based on pairwise connection probabilities and temporal ordering ~\cite{poli_heterochronicity_2026, nicosia_phase_2013})  capture important subsets of these features, but, to our knowledge, no single model combines stochastic node addition, a growing number of neurons, a growing number of modules, hybrid continuous and structured connectivity, and the interaction of external stimuli with recurrent activity in one minimal elementary developmental framework. Given that BNNs likely show a high degree of self-organization (e.g. for finding the appropriate synaptic partner neurons~\cite{Agi2024}), such a model is highly desirable. Finally, we stress from the outset that all of these elementary processes are constantly ongoing during the simulation of our model network, and not manually switched on or off; only module inference takes place at regular intervals, and growth stops at a maximal network size.

\section{Model}

Here we describe the main model of this paper, Model A. Model B is a refinement of Model A and will be described later. A more detailed mathematical as well as a simulation-chronological description of Model A is provided in the Appendices \ref{sec:code_walkthrough_egn} and \ref{sec:simulation_chronological}, respectively. In Appendix \ref{sec:technicalities}, we provide details on network visualization and the external input.

We study a growing recurrent network embedded in two-dimensional space. The aim is to describe, within a minimal developmental framework, how a network can grow while maintaining modular organization. In contrast to fixed-size models, both the total number of neurons and the number of modules are allowed to change during training. The number of modules is pre-determined by the external input. The model combines five features: a spatial connectivity scaffold, binary neural activity, Hebbian synaptic plasticity, correlation-based module detection, and activity-gated structural growth with pruning.

\subsection{Hybrid effective connectivity}
At any time, recurrent interactions are governed by a hybrid effective connectivity,
\begin{equation}
W_{\mathrm{eff}}(t) = [1-\alpha(t)]\,W^{\mathrm{cont}}(t) + \alpha(t)\,W^{\mathrm{str}}(t).
\label{eq:effectice_connectivity}
\end{equation}
The first term, \(W^{\mathrm{cont}}\), is a local distance-dependent scaffold that reflects the
geometric embedding of neurons in the plane. The second term, \(W^{\mathrm{str}}\), is derived
from learned synaptic strengths and the current module assignment, thereby amplifying
within-module interactions relative to between-module interactions. This decomposition is
important for the results below: the continuous term preserves local organization, whereas
the structured term allows detected modules to feed back onto future activity. In adaptive
runs, the mixing parameter \(\alpha(t)\) is increased depending on how well the inferred modules are
separated in activity correlation space.

\subsection{Activity and synaptic adaptation}
At each training epoch, an external stimulus is applied to a designated input layer. This input is designed as an incentive to form modules and in fact pre-determines the number of modules that can be present in the network. Neuronal
activity is binary (neurons are either 'on' or 'off' at any given time step) and is computed from a combination of feedforward drive and recurrent
input followed by thresholding. To prevent later-born neurons from remaining inactive merely
because they do not receive direct external input, the model includes a weak module-level
echo of the stimulus: neurons outside the input layer receive a small fraction of the average
input currently reaching the input neurons of their module. In this way, newly added neurons
can be recruited into ongoing dynamics without leading to globally synchronized high activity with only one module present.

After the activity update, synaptic strengths are modified by a Hebbian plasticity rule with
decay. Connected coactive neurons strengthen their mutual coupling, whereas inactive or weakly used
connections gradually decay. This plastic synaptic matrix provides the substrate from which
the structured connectivity \(W^{\mathrm{str}}\) is rebuilt.

\subsection{Correlation-based module inference}
Module assignment is not fixed in advance. Instead, modules are inferred periodically from correlation
structure accumulated over a recent history window. Module detection uses activity correlations, allowing the partition to reflect network
dynamics rather than only the input statistics. The inferred module labels are then used
immediately to update the structured connectivity and to guide subsequent growth.

\subsection{Activity-gated growth and pruning}
Network growth is controlled by relative activity rather than absolute firing rate. The model
tracks both a fast and a slow exponential moving average of activity and interprets their
difference as an above-baseline growth signal. Once modules have become reliable, this
signal is evaluated at the module level. Modules with above-baseline activity are
eligible for growth, and one target module is selected probabilistically with a fairness
correction that reduces repeated growth into already large modules.

When a growth event occurs, a new neuron is placed near the spatial centroid of the selected
module and connected to nearby neurons through the distance-dependent scaffold. Its initial
synapses are weak but nonzero, so it can participate immediately in activity and learning.
In parallel, weak inter-module connections between rarely coactive neurons are pruned at regular intervals. Growth therefore
adds new local structure where activity is elevated, whereas pruning removes weak
bridges that do not contribute to stable organization.

\section{\label{sec:results}Results}
\subsection{Model A: Snapshots of network growth}

\begin{figure*}
    \centering
    \includegraphics[width=0.95\linewidth]{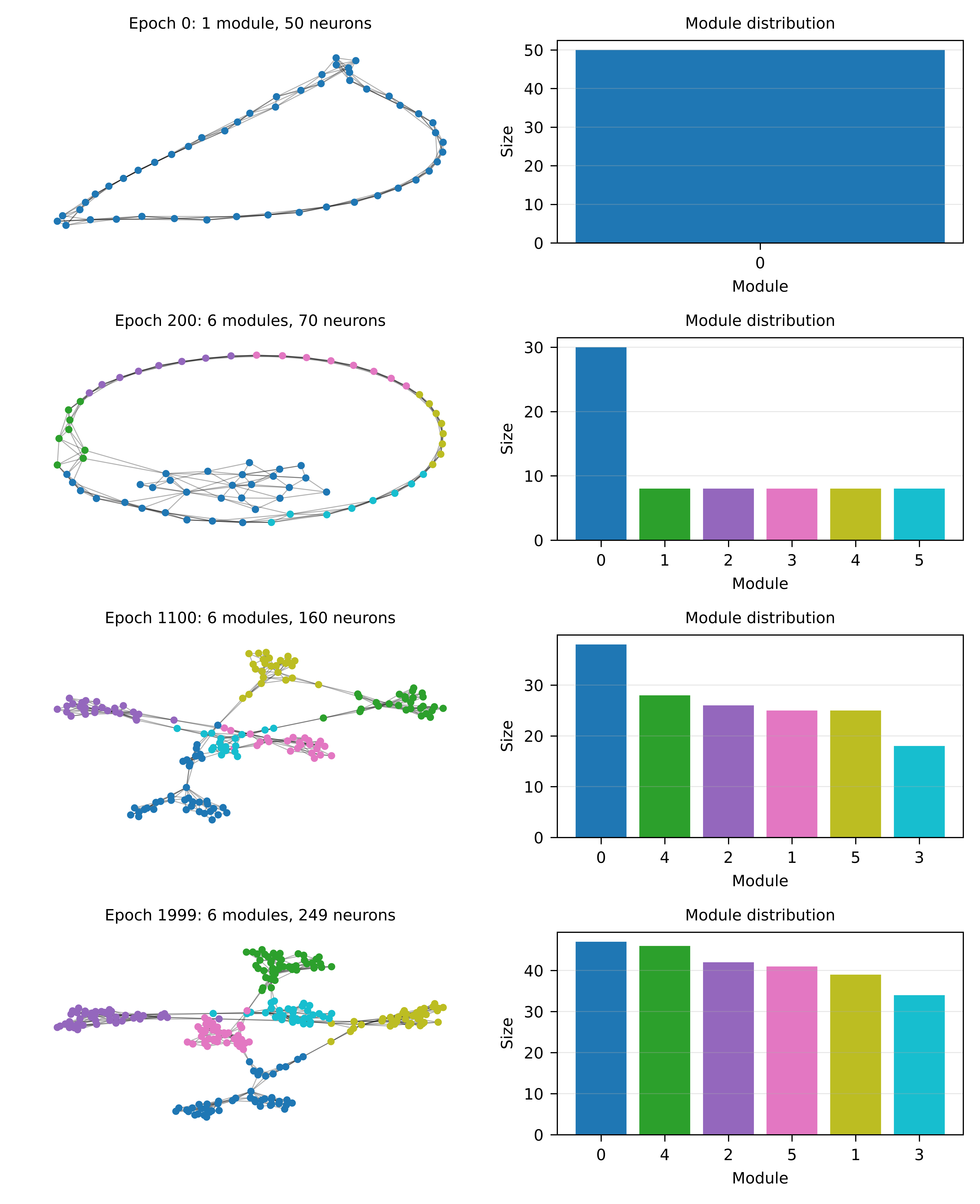}
    \caption{
    Snapshots of a representative Model A growth run. Each row shows the network at one
    epoch together with the corresponding module-size histogram. The network grows from $N=50$ to $N=249$ neurons. All data figures of this article were produced from the simulation data by the published plotting code, which was written and run with AI assistance (Appendix~\ref{sec:ai_tools}).
    }
    \label{fig:timeline_C}
\end{figure*}

We first show the qualitative growth dynamics of Model A. As depicted in
Fig.~\ref{fig:timeline_C}, the network grows from a single initial population into a
multi-module structure. The input ensemble used in this run contains six stimulus-defined
groups, providing a structured drive for module formation; however, the model does not fix
the number of modules in advance. Instead, module number is inferred from the evolving
activity correlations by the clustering procedure described in
Appendix~\ref{sec:code_walkthrough_egn}. The resulting modules remain visible over later snapshots,
even as new neurons continue to be added. This establishes the basic result that Model A
supports continued growth together with stable modular organization. Given that model A's design includes stabilizing mechanisms to protect the modules (see Appendices \ref{sec:code_walkthrough_egn} and \ref{sec:simulation_chronological} for details), this is expected and necessary.

\subsection{Isolating the role of the hybridization parameter \(\alpha\)}
\begin{figure*}
    \centering
    \begin{subfigure}{\textwidth}
        \centering
        \includegraphics[width=\linewidth]{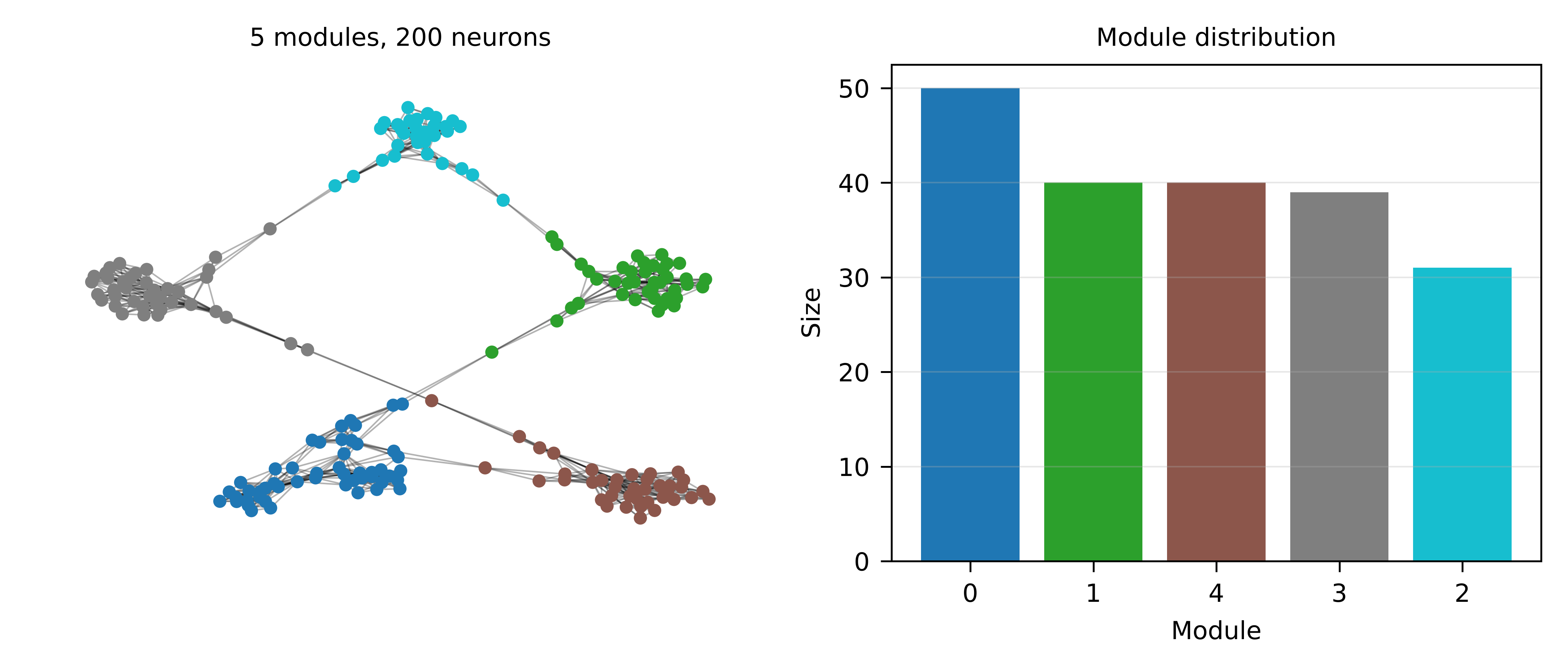}
        \caption{$\alpha=0$ (fixed): recurrence uses only $W^{\mathrm{cont}}$.}
        \label{fig:alpha0-fixed}
    \end{subfigure}

    \vspace{0.6em}

    \begin{subfigure}{\textwidth}
        \centering
        \includegraphics[width=\linewidth]{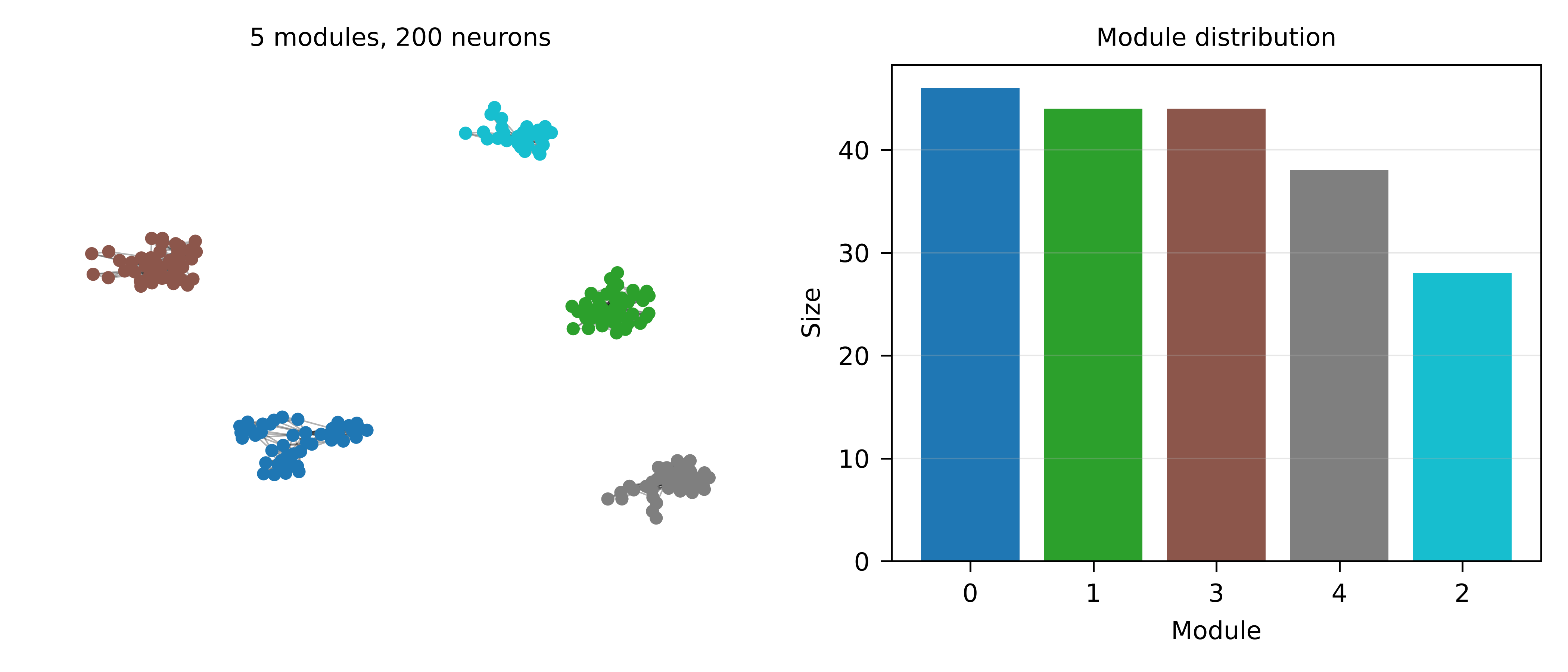}
        \caption{$\alpha=1$ (fixed): recurrence uses only $W^{\mathrm{str}}$.}
        \label{fig:alpha1-fixed}
    \end{subfigure}
    \caption{Model A: Final network visualisations for $\alpha=0$ and $\alpha=1$ (five input clusters). Node
    colours and module-size bars share the same colour mapping.}
    \label{fig:alpha-sweep}
\end{figure*}

The hybridization parameter \(\alpha(t)\in[0,1]\), which is updated after each module-detection event, defines the effective recurrent connectivity $W_{\mathrm{eff}}(t)$ given by Eq.\ref{eq:effectice_connectivity}.
We designed the following numerical experiment to test how the same growing network changes when connectivity is purely geometric or purely structured. The two final networks are shown in Fig.~\ref{fig:alpha-sweep}. In both cases, the module detection algorithm (DBSCAN, see \cite{ester_density-based_1996}) recovers a multi-module partition, but the geometry of the final effective network depends strongly on the recurrent component used during training. With \(\alpha=0\), the final organization follows the spatial scaffold, producing compact modules arranged by local connectivity (Fig.~\ref{fig:alpha0-fixed}). With \(\alpha=1\), the effective recurrence is dominated by the module-weighted structured matrix, leading to a separated modular layout (Fig.~\ref{fig:alpha1-fixed}).

For intermediate values of \(\alpha\), the number of modules and the activity remain unchanged, while the share of the effective weight between modules decreases continuously with \(\alpha\) and almost vanishes at \(\alpha=1\). Overall, this experiment illustrates that \(\alpha\) determines how strongly a previously inferred modular assignment is expressed in the network's effective connectivity \(W_{\mathrm{eff}}(t)\), and therefore how strongly
module structure can become self-reinforcing through the recurrent correction step.

\subsection{Tracing activity and connectivity during growth}

To examine how individual neurons participate in the developing network, we performed a
tracing experiment during a representative growth run of model A. The network was trained on a three-cluster input ensemble (see Appendix \ref{sec:technicalities}). During the run, we recorded activity and
connectivity for every neuron from its birth epoch onward.

\begin{figure}
    \centering
    \includegraphics[width=0.49\linewidth]{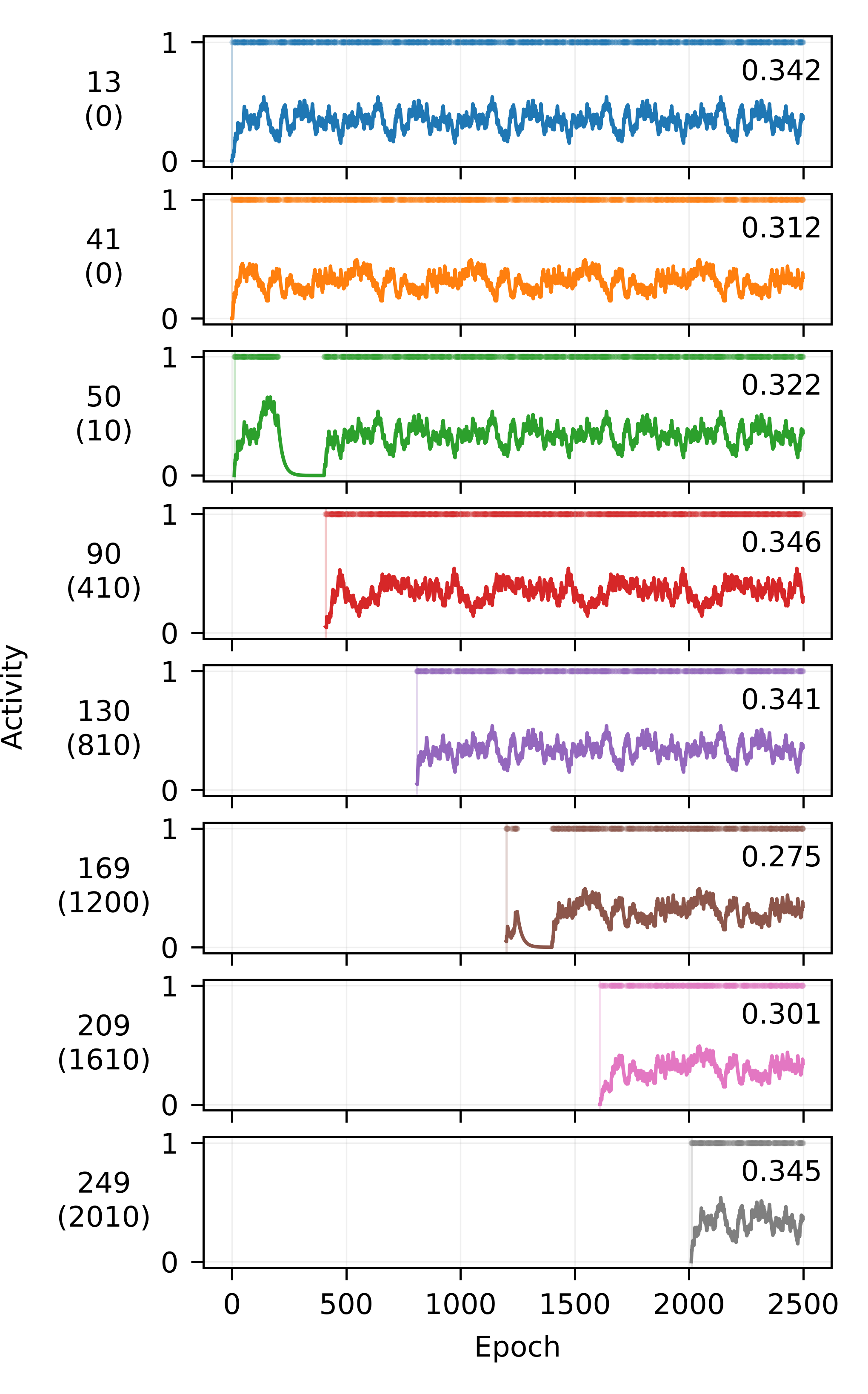}
    \caption{
    Birth-aligned activity traces for representative neurons. Dots mark binary activity
    events and solid lines show exponentially smoothed activity; inset numbers on the right
    give the mean post-birth activity. Neurons born at different developmental stages
    enter a similar sparse activity regime, with mean activities around \(0.3\), close
    to the value expected for selective participation in one of three input clusters.
    The transient silence of the neuron born at epoch \(10\) shows that recruitment is
    not automatic, but depends on sufficient module echo and recurrent support from
    provisionally active neighbours.
    }
    \label{fig:activity-traces}
\end{figure}

\begin{figure}
    \centering
    \includegraphics[width=0.49\linewidth]{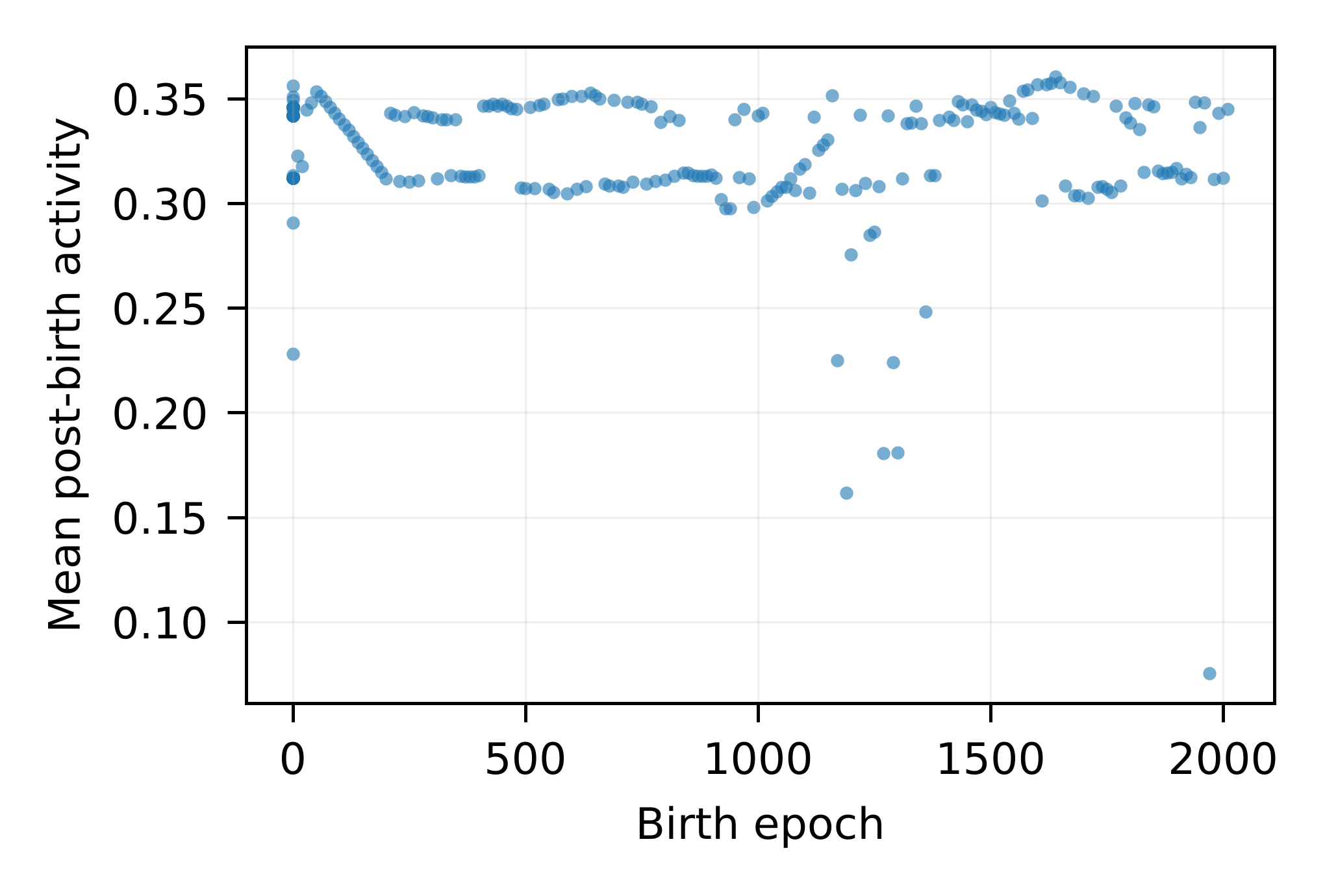}
    \caption{
    Mean post-birth activity versus birth epoch for all neurons in the final network. Each dot is one neuron.
    A neuron that is active only in the epochs in which its own input cluster is stimulated has a mean
    activity equal to the fraction of epochs with that cluster. The two visible bands reflect
    these fractions (0.31 and about 0.34). Neurons below the bands were transiently
    silent between two module inferences (cf.\ Fig.~\ref{fig:activity-traces}).
    }
    \label{fig:birth-activity}
\end{figure}

\begin{figure}
    \centering
    \includegraphics[width=0.49\linewidth]{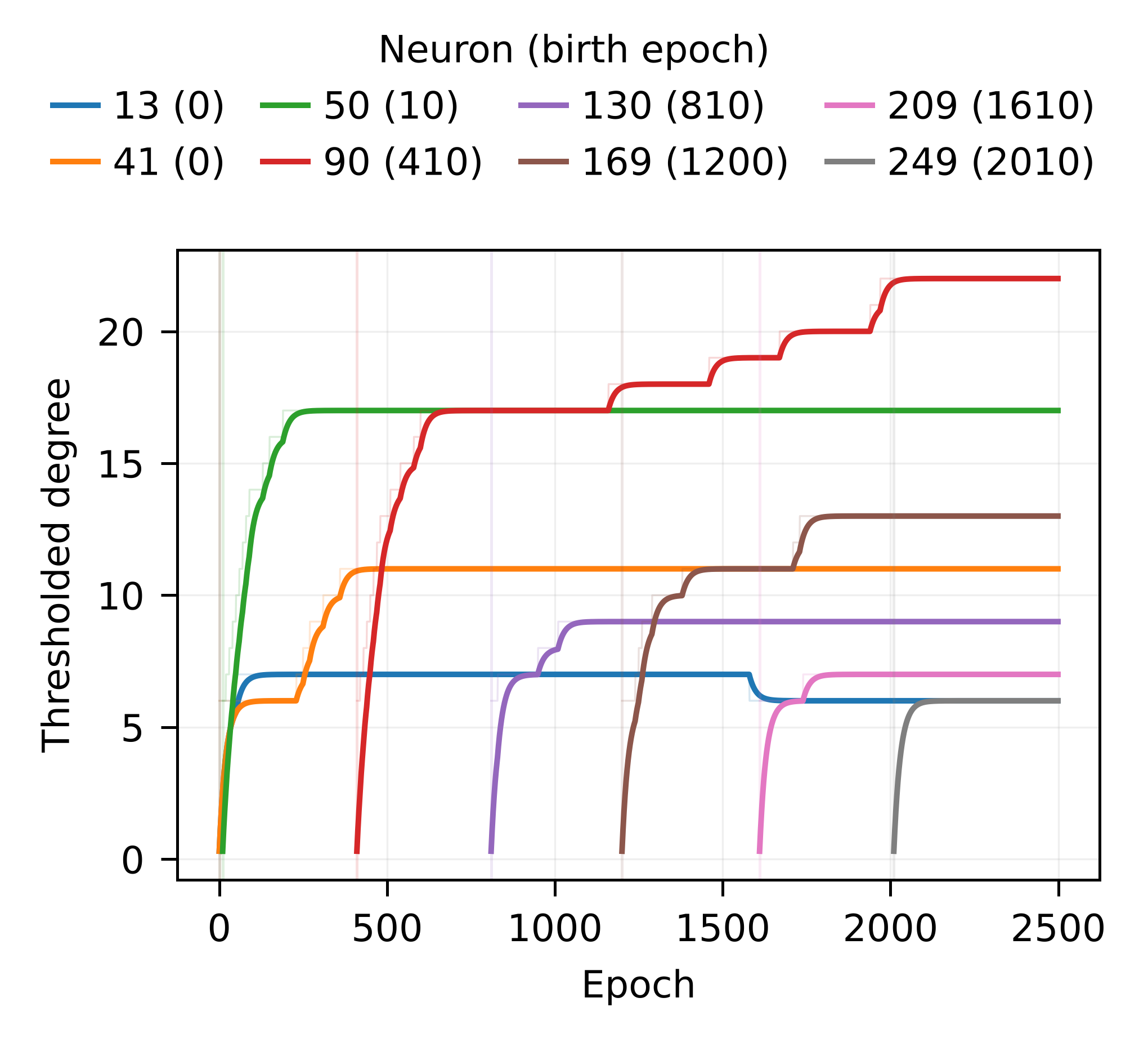}
    \caption{
    Birth-aligned degree traces for the same representative neurons as in
    Fig.~\ref{fig:activity-traces}. Degree is computed from the thresholded effective
    connectivity \(W_{\mathrm{eff}}\). After birth, the degree of a neuron rises quickly, as Hebbian
    strengthening pushes its initial scaffold connections above threshold. Later, the
    degree increases in steps when new neurons are added in its neighborhood, separated
    by long plateaus.
    }
    \label{fig:degree-traces}
\end{figure}

Representative birth-aligned activity traces are shown in Fig.~\ref{fig:activity-traces}.
To test whether these examples reflect the full population, we also measured the mean
post-birth activity of every neuron as a function of its birth epoch
(Fig.~\ref{fig:birth-activity}). Finally, to compare functional recruitment with structural
integration, we computed the degree of the same representative neurons from the thresholded
effective connectivity \(W_{\mathrm{eff}}\) (Fig.~\ref{fig:degree-traces}). These
measurements show how activity and connectivity co-evolve as the network grows.

Together, the results shown in Figs.~\ref{fig:activity-traces}-\ref{fig:degree-traces} show that Model A reaches a regime in which structural growth and
functional participation remain coupled. Neurons added at different developmental times do
not merely persist as passive structural additions, but generally acquire both activity and
supra-threshold connectivity. At the same time, their mean activity remains far below one (inset numbers in Fig.~\ref{fig:activity-traces}),
indicating that neuronal activity is sparse rather than globally synchronized. Thus, the main
result of this experiment is that the model can continue to grow while inserting new neurons
into existing functional modules without destroying sparse modular activity.

\subsection{Testing the mechanisms of Model A}
To test whether the mechanisms introduced to alleviate the problems described in the Discussion are truly needed, we removed them one at a time in the set-up of Fig.~\ref{fig:timeline_C} (Table~\ref{tab:ablations}). Without module-local growth decisions, one module takes about three quarters of the network. Without the module echo, almost all newborn neurons stay silent and are grouped into one large module. When the input becomes sparser during the run, a fixed growth threshold stops growth early, whereas the signal relative to a slow baseline keeps growth going.

\begin{table}
\caption{\label{tab:ablations}Model A with single mechanisms removed (set-up of Fig.~\ref{fig:timeline_C}, five runs each). $N$: final number of neurons; $Q$: modularity; silent: newborn neurons that stay silent. In the last two rows, the input becomes sparser during the run (an increasing fraction of epochs without stimulus).}
\begin{ruledtabular}
\begin{tabular}{lcccc}
Removed mechanism & $N$ & Largest module (\%) & $Q$ & Silent \\
\hline
none & 243--249 & 19--25 & 0.77--0.81 & 0--1 \\
module-local growth decision & 154 & 74 & 0.37 & 0 \\
module echo & 249 & 76--77 & 0.25--0.28 & 198--199 \\
growth signal relative to baseline & 230 & 20--22 & 0.78--0.81 & 0--4 \\
none, sparser input & 244--246 & 20--23 & 0.80--0.82 & 0--1 \\
relative growth signal, sparser input & 199--203 & 18--22 & 0.80--0.81 & 0--1 \\
\end{tabular}
\end{ruledtabular}
\end{table}

\subsection{Model B: preferential attachment and connector hubs}

The results presented above show that Model A can sustain growth while maintaining modular
organization. However, its growth rule remains local: after a target module \(m\) (see Appendix \ref{sec:simulation_chronological} for details) has
been selected, a new neuron is placed near the module centroid, connected to nearby
vertices, and assigned to that module. This reinforces local neighborhood structure
within modules, but does not by itself favor the formation of hubs, i.e.\ vertices with
unusually large degree that play a central structural role. In complex networks, such
hubs commonly arise when growth is combined with preferential attachment, so that
already well-connected vertices are more likely to attract further edges~\cite{barabasi_emergence_1999}. Model B
therefore extends Model A by retaining the spatial scaffold while adding two explicit new model ingredients:
an explicit preferential-attachment rule and a special connector-hub vertex class. This allows
some vertices to take on an intermodular role rather than remaining ordinary members of
a single module. We now describe the extensions of Model A that lead to Model B. All other properties of Model B are shared with Model A and can be found in the Appendices~\ref{sec:code_walkthrough_egn} and~\ref{sec:simulation_chronological}.

When a growth event occurs, a new vertex \(v\) is first classified either as an ordinary
module vertex or, with probability \(p_{\mathrm{hub}}\), as a connector hub. In the latter
case it is assigned the special label
\[
\mu(v)=-1,
\]
whereas ordinary vertices receive the label of the selected target module,
\(\mu(v)=m\). The position \(x_v\) is chosen near the centroid of the target module for
ordinary vertices, and near the mean of several module centroids for connector hubs.
After placement, a total number \(m_{\mathrm{tot}}\) of initial edges is assigned. Targets are sampled from the relevant candidate set \(\mathcal C\) with probability
\begin{equation}
\Pi(i\mid \mathcal C)=\frac{k_i}{\sum_{j\in\mathcal C} k_j},
\label{eq:attachment_kernel}
\end{equation}
where \(k_i\) denotes the current degree of vertex \(i\) in the graph induced by
\(W^{\mathrm{cont}}\). For ordinary vertices, the initial edges are split into
within-module and nonlocal parts according to
\[
m_{\mathrm{out}} \sim \mathrm{Binomial}\!\bigl(m_{\mathrm{tot}},\,1-p_{\mathrm{within}}\bigr),
\qquad
m_{\mathrm{in}}=m_{\mathrm{tot}}-m_{\mathrm{out}},
\]
with a small probability \(p_{\mathrm{force}}\) of enforcing at least one nonlocal edge.
The corresponding candidate sets are
\[
\mathcal C_{\mathrm{in}}=\{i:\mu(i)=m\},
\qquad
\mathcal C_{\mathrm{out}}=\{i:\mu(i)<0\}\cup\{i:\mu(i)\ge 0,\ \mu(i)\neq m\}.
\]
Targets in both sets are sampled by the preferential-attachment kernel above (Eq.~\ref{eq:attachment_kernel}). If
\(m_{\mathrm{out}}>0\), nonlocal attachment is biased toward connector hubs: approximately
a fraction \(b_{\mathrm{hub}}\,m_{\mathrm{out}}\) of those edges is first assigned to
vertices with \(\mu<0\), and only the remainder is attached to ordinary vertices in other
modules. If the new vertex is itself a connector hub, its initial targets are sampled
across several modules, again by preferential attachment.

Once the target set has been selected, each new edge \((v,i)\) is assigned a weight in
the continuous connectivity matrix through the Gaussian kernel
\[
W^{\mathrm{cont}}_{vi}=\exp\!\left(-\frac{\|x_v-x_i\|^2}{2\sigma_{\mathrm{new}}^2}\right),
\]
up to the lower bounds used for intermodular edges. In addition, with probability
\(p_{\mathrm{bridge}}\), Model B inserts one extra bridge edge after growth: a source
vertex \(u\) is selected in the active module by degree-proportional attachment, and the
target \(v\) is chosen either from the connector-hub population with probability
\(b_{\mathrm{hub}}\) or from other modules otherwise, again according to degree-proportional
attachment. Connector hubs are also maintained dynamically: edges incident to vertices
with \(\mu<0\) are treated as effectively intermodular in the structured component,
pruning skips such vertices, activity-based reclustering is applied only to the
nonconnector population, and each connector hub receives the largest input of the input neurons it is connected to. Thus, Model B preserves the spatial scaffold of Model A, but
reorganizes growth so that intermodular connectivity is concentrated onto a persistent
connector-hub population rather than being spread broadly across ordinary module members.

The intended topological effect is twofold. First, the degree distribution \(P(k)\) should
be right-skewed and heavy-tailed~\cite{bullmore_economy_2012, sporns_organization_2004},
with an approximate power-law regime $P(k)\sim k^{-\gamma}, k\gg 1,$ where \(2<\gamma<3\). At the same time, the mean degree should remain finite
(\(\langle k\rangle<\infty\))~\cite{laughlin_communication_2003}, so the power law should
show a finite-size cutoff rather than extending indefinitely. Second, clustering should
show a hierarchical dependence on degree~\cite{ravasz_hierarchical_2003},
$C(k)\sim k^{-\beta},$
with \(\beta\approx 1\), where \(C(k)\) is the average local clustering coefficient of
all nodes with degree \(k\). In a random network, by contrast, clustering is approximately
flat because it does not depend systematically on degree.

\subsection{Topological properties of Model B}
To evaluate whether the modified growth rule produces the intended scale-free and
hierarchical signatures, Model B was trained for \(6000\) epochs on synthetic input
patterns with six clusters. Accordingly, the learned network is organized around six
ordinary stimulus-defined modules, while the additional class with label \(-1\) in the
final visualization corresponds to the connector-hub population introduced in Model B. The network remains modular, and the connector hubs carry most of the connections between modules.
Topological measurements were carried out on the graph induced by \(W^{\mathrm{cont}}\).
For both the degree distribution \(P(k)\) and the clustering function \(C(k)\), exact-degree
points were plotted on log--log axes and a scaling line was fitted to logarithmically binned data over the same
scaling region. In addition to the final \(6000\)-epoch network, the clustering function
was also inspected after \(1000\), \(2000\), and \(4000\) epochs of the same run in order to track its
evolution.

\begin{figure}[H]
    \centering
    \begin{subfigure}[t]{0.49\linewidth}
        \centering
        \includegraphics[width=\linewidth]{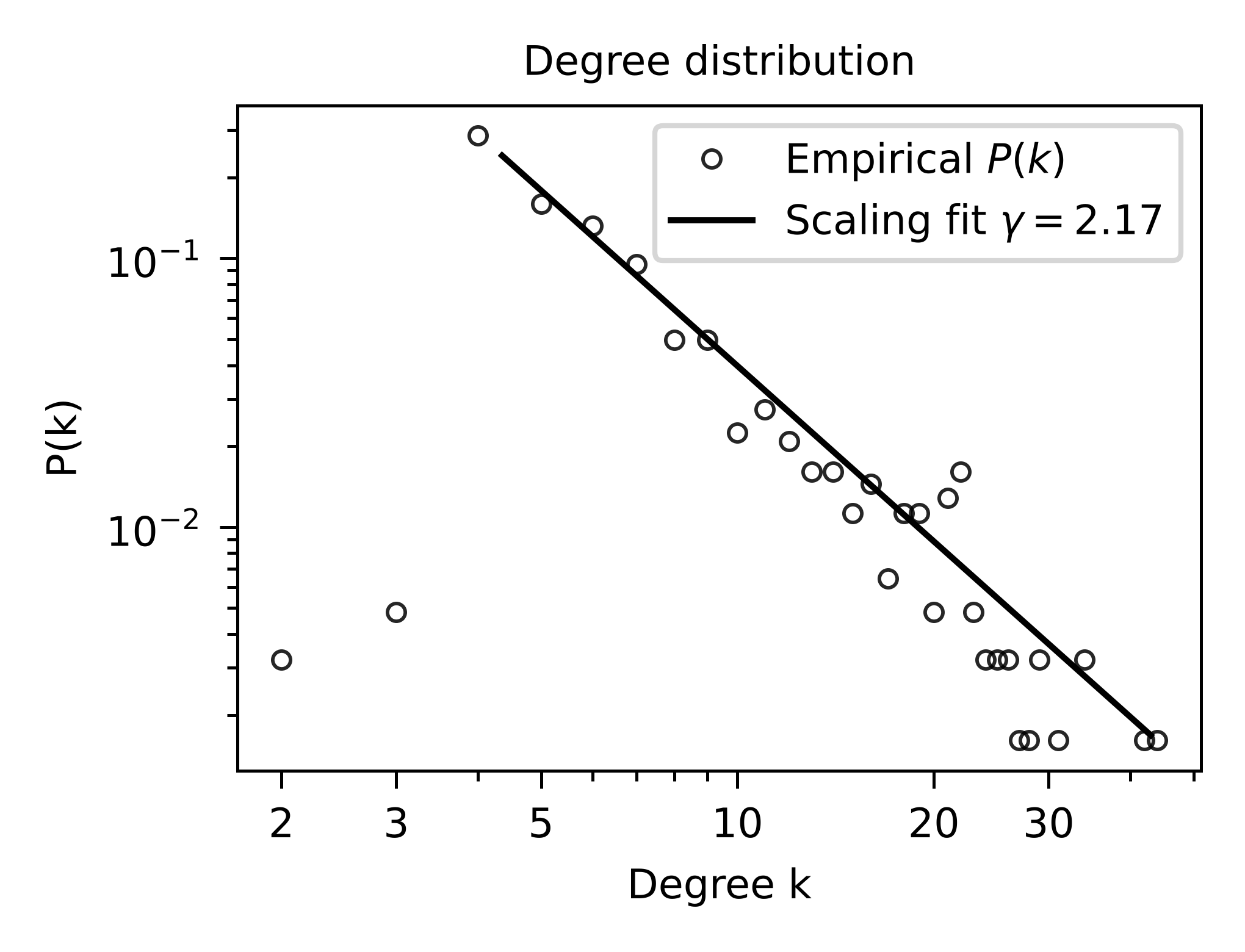}
        \caption{Degree distribution after \(6000\) epochs.}
        \label{fig:v4_degree_6000}
    \end{subfigure}
    \hfill
    \begin{subfigure}[t]{0.49\linewidth}
        \centering
        \includegraphics[width=\linewidth]{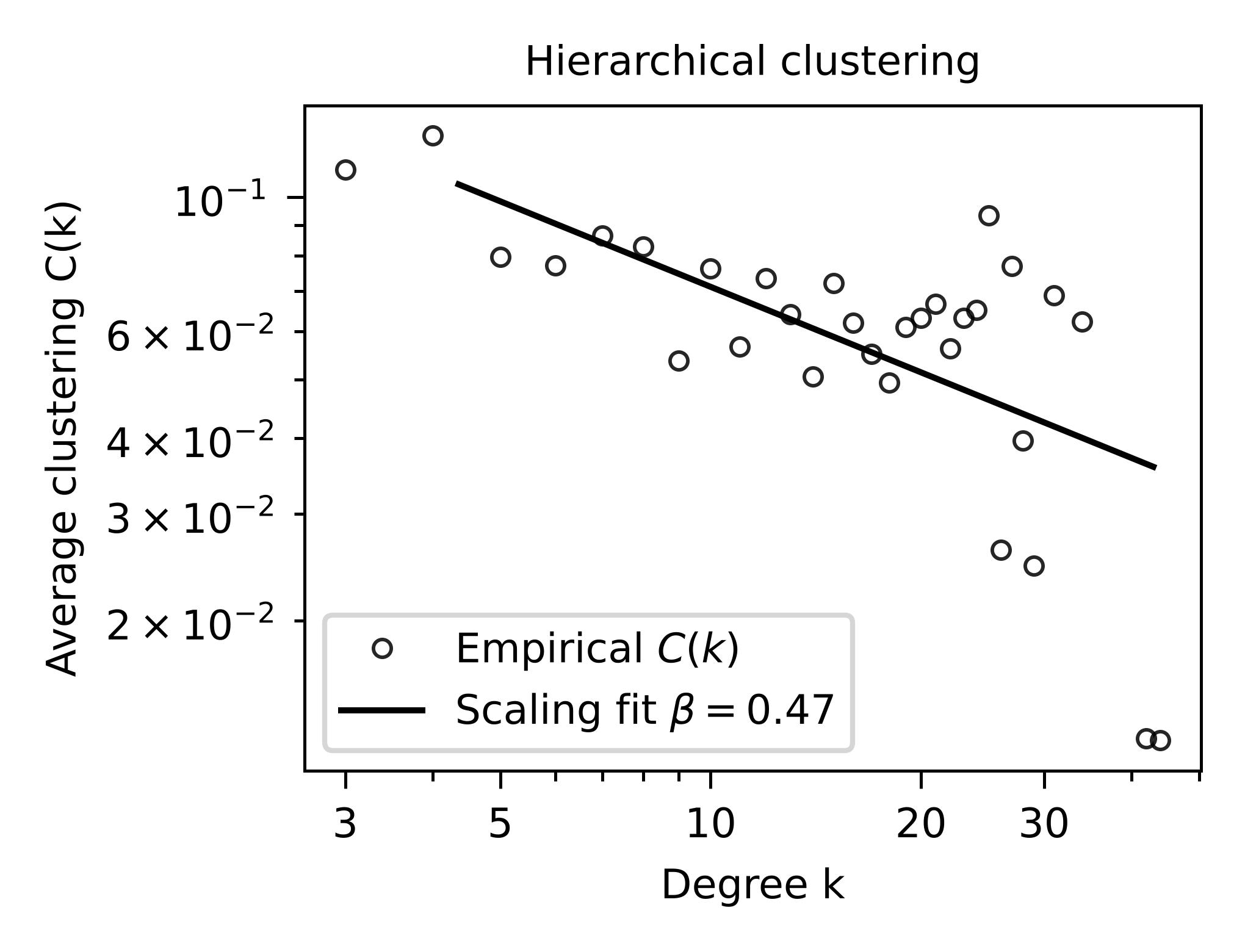}
        \caption{Clustering function after \(6000\) epochs.}
        \label{fig:v4_clustering_6000}
    \end{subfigure}
    \caption{Topological scaling properties of Model B after \(6000\) epochs.}
    \label{fig:v4_scaling_6000}
\end{figure}

\begin{figure}[H]
    \centering
    \includegraphics[width=\linewidth]{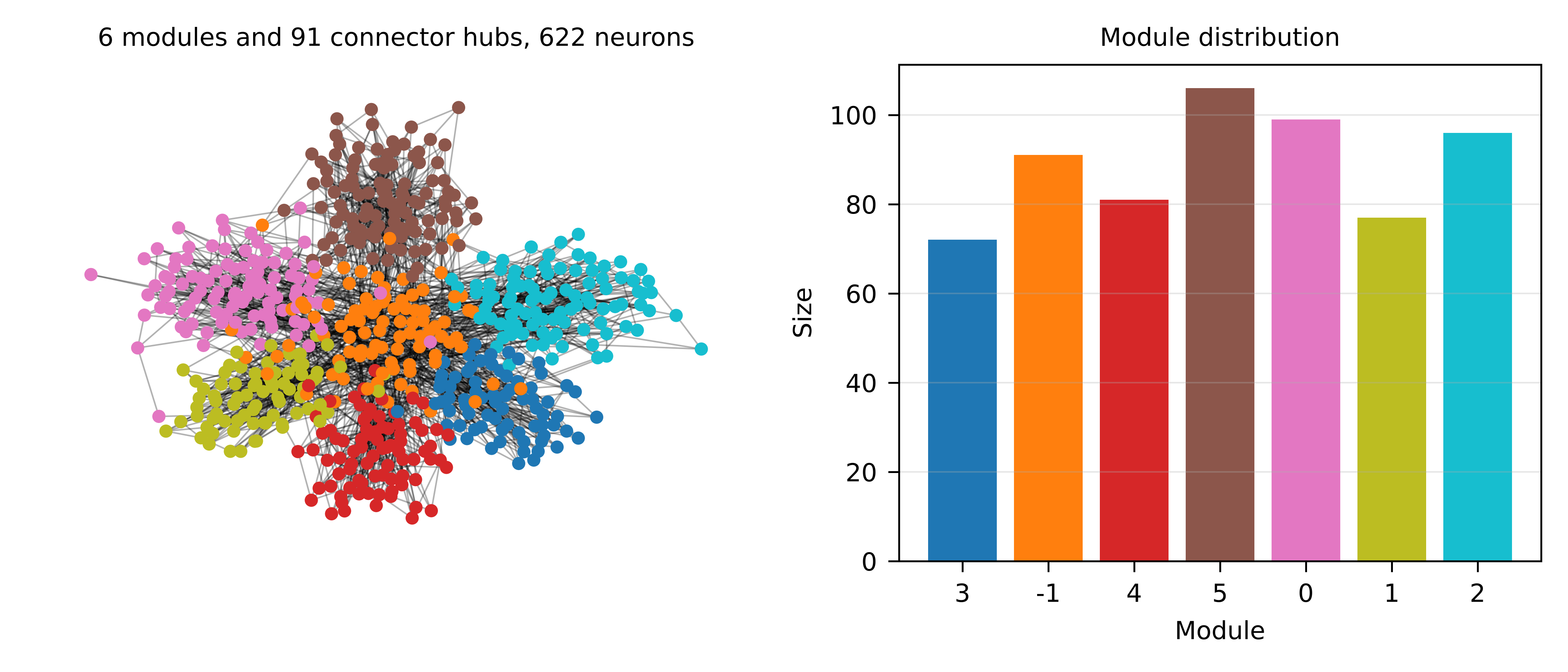}
    \caption{Model B: final network after \(6000\) epochs. The ordinary learned modules correspond to the six clustered input groups, while the bar labeled \(-1\) denotes the connector-hub population.}
    \label{fig:v4_network_6000}
\end{figure}

\begin{figure}[H]
    \centering
    \begin{subfigure}[t]{0.49\linewidth}
        \centering
        \includegraphics[width=\linewidth]{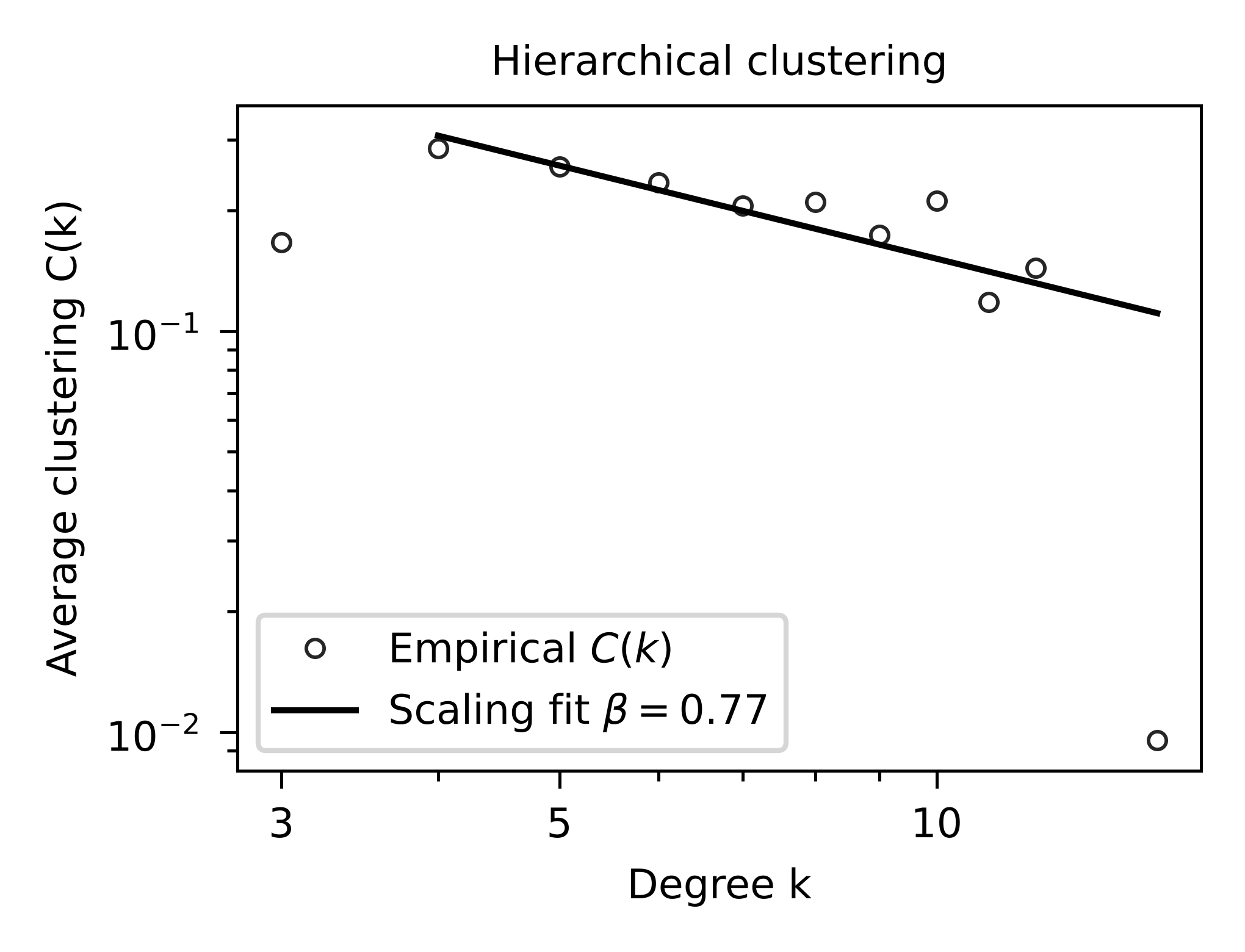}
        \caption{\(1000\) epochs.}
        \label{fig:v4_clustering_300}
    \end{subfigure}
    \hfill
    \begin{subfigure}[t]{0.49\linewidth}
        \centering
        \includegraphics[width=\linewidth]{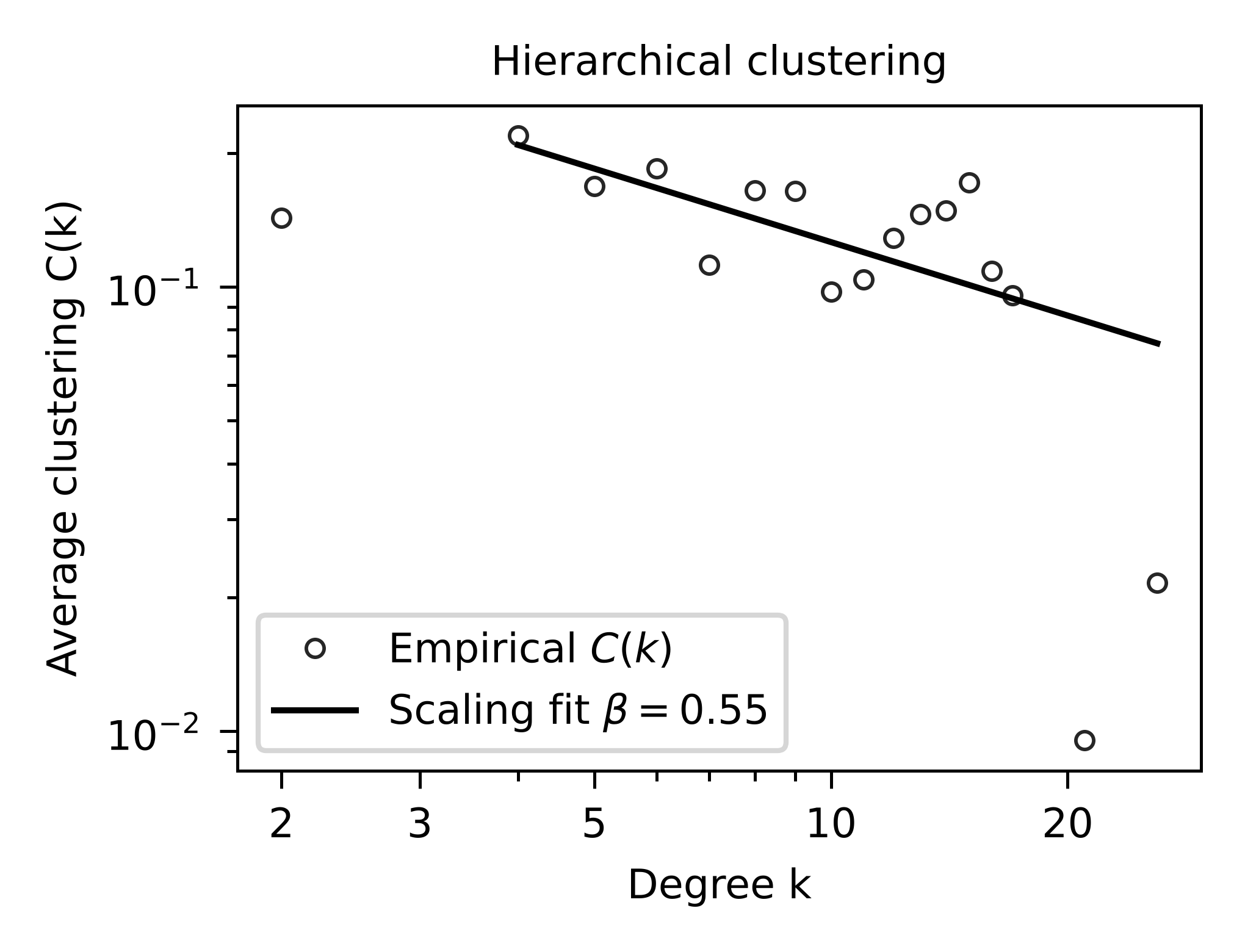}
        \caption{\(2000\) epochs.}
        \label{fig:v4_clustering_1000}
    \end{subfigure}

    \vspace{0.6em}

    \begin{subfigure}[t]{0.49\linewidth}
        \centering
        \includegraphics[width=\linewidth]{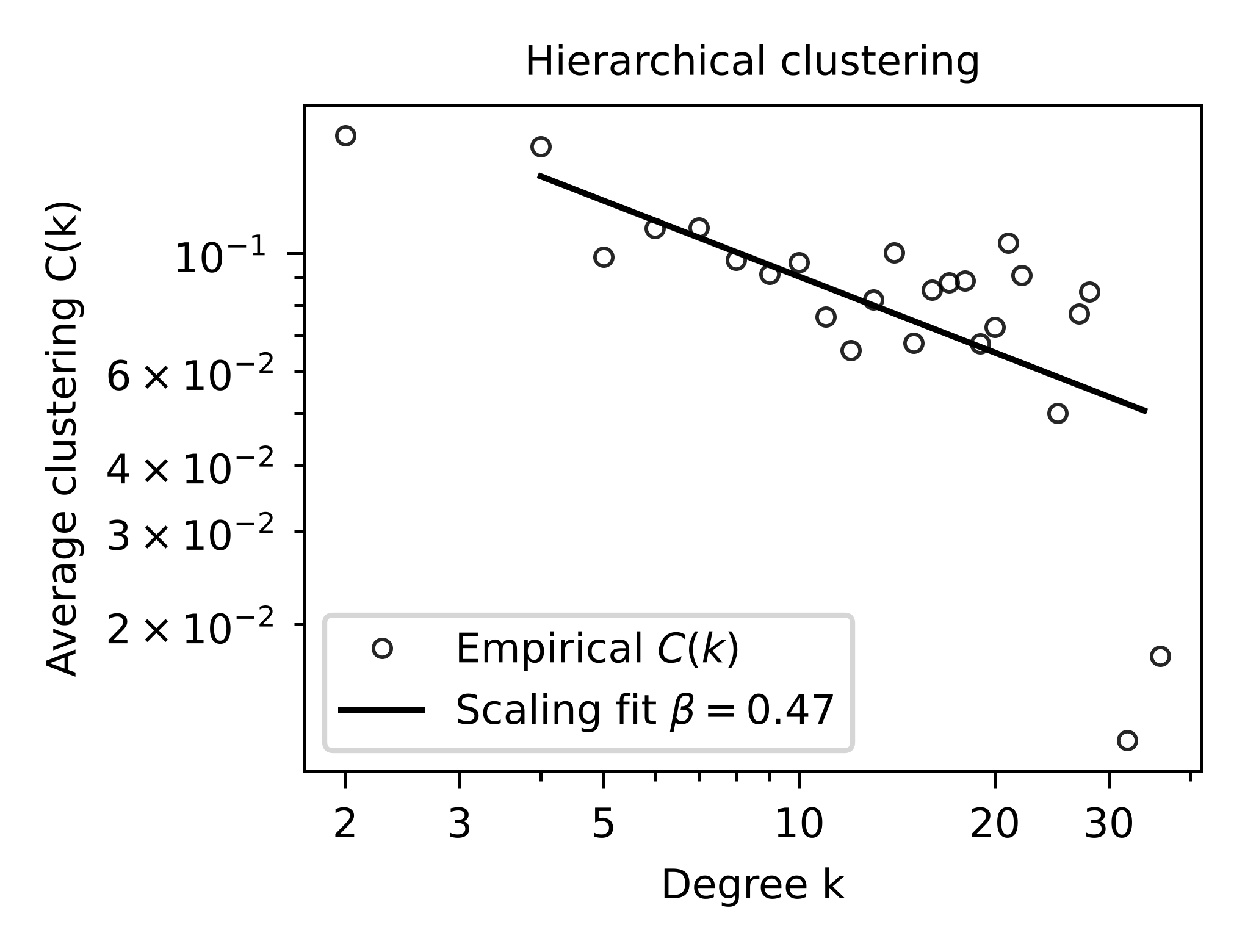}
        \caption{\(4000\) epochs.}
        \label{fig:v4_clustering_4000}
    \end{subfigure}
    \hfill
    \begin{subfigure}[t]{0.49\linewidth}
        \centering
        \includegraphics[width=\linewidth]{figures/clustering_6000.png}
        \caption{\(6000\) epochs.}
        \label{fig:v4_clustering_progress_6000}
    \end{subfigure}
    \caption{Model B: temporal development of the clustering function \(C(k)\).}
    \label{fig:v4_clustering_progress}
\end{figure}

Several conclusions arise from visual inspection of Figs.~\ref{fig:v4_scaling_6000} and ~\ref{fig:v4_clustering_progress}.
The final \(6000\)-epoch network exhibits a scale-free degree distribution of the form
$P(k)\sim k^{-\gamma},$
with fitted exponent
$\gamma \approx 2.17,$
which lies in the expected range \(2\lesssim \gamma \lesssim 3\). At the same time, the
clustering function is still well described by
$C(k)\sim k^{-\beta},$
with fitted exponent
$\beta \approx 0.47$
at \(6000\) epochs. Across five runs, $\gamma=2.17$--$2.26$ and $\beta=0.44$--$0.49$.

Moreover, one can observe a clear trend in the clustering exponent \(\beta\), i.e.\ the
exponent in the scaling law \(C(k)\sim k^{-\beta}\): it decreases as the network continues
to grow. More precisely, the fitted values evolve from
\[
\beta \approx 0.77 \;\; \text{at } 1000 \text{ epochs}, \qquad
\beta \approx 0.55 \;\; \text{at } 2000 \text{ epochs}, \qquad
\beta \approx 0.47 \;\; \text{at } 4000 \text{ epochs}.
\]

This trend reflects the way the network is constructed. In the early stage of growth,
modules are still relatively well separated, so high-degree vertices act mainly as connector
hubs between otherwise weakly connected groups. In that regime, the number of possible
neighbor pairs around such vertices grows as
\[
\binom{k}{2}=\frac{k(k-1)}{2}=\mathcal O(k^2),
\]
whereas the number of closed triangles remains comparatively small because many neighbors
belong to different modules. Consequently, the clustering function
\[
C(k)=\left\langle
\frac{\text{number of triangles attached to }i}
{\text{number of triples centered on }i}
\right\rangle_{k_i=k}
\]
decays steeply with degree, leading to a large value of \(\beta\). As growth continues, however,
repeated hub-mediated attachment and bridge formation preserve communication between
modules. The neighborhoods of high-degree vertices therefore become less cleanly
partitioned, triangle closure is less strongly suppressed, and the numerator in \(C(k)\)
grows faster than in the early stage, even though the denominator still increases rapidly
with \(k\). As a result, \(C(k)\) decays more slowly with degree, yielding \(\beta<1\). Without the connector-hub class, \(C(k)\) decreases more weakly with degree, so the connector hubs contribute to this decrease.
Thus the smaller value of \(\beta\) should not be interpreted simply as a failure to reproduce
the idealized hierarchical law, but rather as the structural tradeoff of a more flexible model
that maintains modularity and intermodule exchange during continued growth. At the same
time, the temporal decrease of \(\beta\) is qualitatively consistent with work by Xuan et al.~\cite{xuan_growth_2006},
who likewise report that \(\beta\) is close to \(1\) in the early stage and decreases as the
network expands.

\section{\label{sec:discussion}Discussion}
We have presented two models (Model A and Model B) for growing modular networks. The models consist of algorithms governing interactions between spatial embedding, external input, synaptic plasticity, ongoing neuronal activity, pruning of weak connections and enhancement of strong connections. Our central aim was the design of algorithms that result in stable growth together with modularity and realistic statistical properties of both network activity and network connectivity statistics. Overall, our work highlights that modules can form in growing neuronal networks (Fig.~\ref{fig:timeline_C}) in a controlled manner (Fig.~\ref{fig:alpha-sweep}), giving rise to hallmarks of biological neuronal networks, including sparse neuronal activity (Figs.~\ref{fig:activity-traces} and \ref{fig:birth-activity}), different rates of degree growth (Fig.~\ref{fig:degree-traces}) and finally broad power-law distributed degrees and hierarchical clustering (Figs.~\ref{fig:v4_scaling_6000} and
\ref{fig:v4_clustering_progress}).

\subsection{Design choices for Model A and B}
In practice, attempting to realize these desirable features  simultaneously revealed a sequence of concrete design difficulties that resulted in the controlled setups of our Models A and B. We here summarize the exploratory development process that led to the two models
presented in this article. 

A first problem was that sustained growth and clear modular organization did not arise robustly under the same conditions. When growth was too permissive, the network expanded readily, but activity correlations tended to homogenize and module detection collapsed toward a single dominant population, akin to a winner-take-all effect. Conversely, when activity remained selective enough to support several clearly separated modules, growth often became weak or stopped altogether. This exposed a basic growth--modularity trade-off: the very conditions that favored continued expansion often blurred the correlation structure from which modules were inferred, whereas the conditions that stabilized modules could suppress further structural development.

A second problem was that the signals driving growth and the signals defining modules were operating on incompatible timescales. Module structure was estimated from correlation patterns accumulated over many epochs, while growth was initially triggered by a short-term global activity statistic. Therefore, the growth rule could fail once overall firing rates drifted downward, even if meaningful relative coactivity persisted, and it could also overreact to transient activity fluctuations. Moreover, once several modules existed, a single global trigger introduced a structural bias, because a slightly larger or more active module could attract a disproportionate share of subsequent neuron addition. This motivated replacing an absolute global threshold by relative-to-baseline activity signals and coupling growth decisions to module-local coactivity, together with a fairness correction that reduces runaway dominance of already large modules.

\begin{figure}
    \centering
    \includegraphics[width=0.8\linewidth]{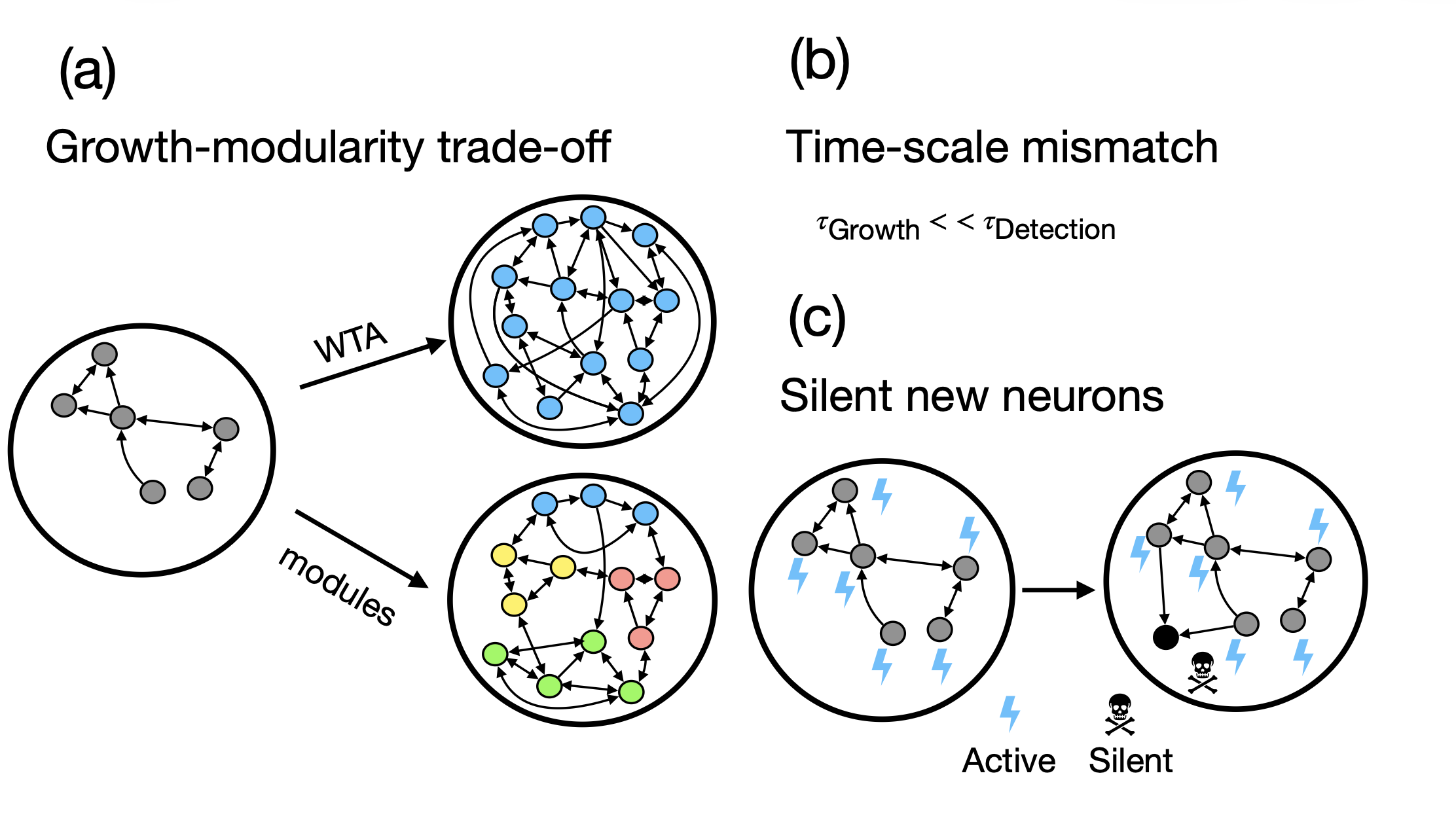}
    \caption{
   Major pitfalls overcome by models A and B. (a): Growth-modularity trade-off leading to WTA networks with only one module: when the network grows too fast, the initial network (left) only develops one large module (right, top), instead of many smaller ones (right, bottom). (b): A mismatch of timescales for triggering growth and detecting modules can stall growth or favor a single module. (c): Newborn neurons can stay silent because they receive too little input.
    }
    \label{fig:SummaryDiscussion}
\end{figure}

A third difficulty emerged even after this issue had been alleviated: structurally added neurons were not necessarily functionally integrated. In particular, when external stimuli were injected only into the initial input coordinates, later-born neurons could acquire nontrivial degree while still remaining almost completely silent, because recurrent input alone was too weak to recruit them reliably. As a result, structural growth by itself was insufficient: newborn neurons needed a mechanism that would couple them to the ongoing module dynamics soon after birth, so that they could participate in activity, Hebbian reinforcement, and subsequent module evolution. These pitfalls are summarized in Fig.\,\ref{fig:SummaryDiscussion}.

Model A was developed to resolve precisely these three problems simultaneously. It retains a spatial scaffold and hybrid effective connectivity, but combines them with module-sensitive growth control and an explicit mechanism for the early functional recruitment of newly added neurons. In this sense, Model A should be understood as the minimal model that emerged from reconciling continued growth, stable yet flexible modular organization, and functional integration of newborn neurons within one developmental framework. These insights were obtained through a broad series of exploratory experiments in which input structure, growth rules, recurrent coupling, locality parameters, and module-detection schedules were systematically varied to identify the main failure modes of the model. Removing the corresponding mechanisms from Model A leads to a single dominating module, to silent newborn neurons, or to growth that stops early (Table~\ref{tab:ablations}). With all mechanisms in place (first row of Table~\ref{tab:ablations}), the trade-off between growth and modularity is not observed: the modules are preserved even when growth is made ten times faster.

A useful aspect of the present construction is that, unlike the more explicitly prescribed modular-growth rules in ~\cite{kim_modelling_2005} and ~\cite{xuan_growth_2006}, it does not impose a rigid hierarchical architecture from the outset. In ~\cite{kim_modelling_2005}, new vertices choose a module and attach within it by preferential attachment, while modules are reorganized by an explicit division-and-independence rule once a size threshold is reached; in ~\cite{xuan_growth_2006}, the network is built on a fixed hierarchical modular scaffold with prescribed levels, module grouping, and in-module connection probabilities. In contrast, the present model was designed to balance three competing requirements within a growing developmental network: stable modules, continued growth, and sustained intermodule communication. This balance is reflected in the results.
A further biologically plausible feature of Model A is that neurons get integrated into the growing network at different speeds (Fig.~\ref{fig:degree-traces}), so that slow growth periods alternate with more rapid ones. Different growth regimes have also been observed in BNNs~\cite{nicosia_phase_2013}. It would be an interesting point of further study to quantitatively compare the different growth regimes in BNNs and our growing ANNs.

\subsection{Towards growing electronic networks}
How can electronic circuits capable of growth and structural evolution emulate fundamental mechanisms underlying the development of biological nervous systems, and what advantages might they offer over contemporary computing architectures and artificial intelligence (AI)?
Over the past three decades, memristive devices have emerged as promising complements to established silicon-based complementary metal–oxide–semiconductor (CMOS) technology~\cite{Chua1971Memristor, Strukov2008Missing, Adamatzky2014MemristorNetworks, Ielmini2016ResistiveSwitching, Burr2017Neuromorphic, Dittmann2021Nanoionic, Wang2022Emerging, ziegler_bio-inspired_2024}. Their history-dependent resistance and potential for non-volatile information storage have motivated extensive research into universal memories and in-memory computing, particularly crossbar architectures enabling energy-efficient matrix–vector multiplication~\cite{Zidan2018Future, Wang2022Emerging, Wang2020Volatile, Mannocci2023InMemory, Zhu2020Review, Huang2024Accelerators, Wan2022ComputeInMemory, Ambrogio2023AnalogAI, LeGallo2024FourQuadrant}. Moreover, their ability to emulate biological learning rules, such as spike-timing-dependent plasticity (STDP), makes them attractive building blocks for neuromorphic engineering~\cite{Markram2012STDP, SerranoGotarredona2013STDP, Diederich2018STDP, Wu2019Dendritic, LinaresBarranco2011STDP}.
However, exploiting memristive devices merely to extend conventional CMOS technology may substantially underestimate their potential. Although CMOS compatibility is essential for integration into silicon-based circuits, relaxing this constraint considerably expands the accessible materials space, physical mechanisms, and system architectures. Guided by the observation that biological nervous systems are not CMOS-compatible, alternative technological concepts may emerge, particularly those enabling fabrication, growth, and operation under near-ambient conditions.
Promising examples include dynamically reconfigurable nanoscale networks, memristive networks and liquid-based information-processing systems~\cite{Stieg2014AtomicSwitch, DiazAlvarez2019Nanowire, Milano2022Reservoir, Robin2021Ionic, Kuncic2021Nanowire, Terasa2023Pathways, Hochstetter2021Avalanches, Milano2022Reservoir,Daniels2023Brainlike,Vahl2024SelfAssembled, birkoben_matter_2024, Nikiruy2024Blooming}. Considerable research has addressed the emergence of critical dynamics in such networks and circuits~\cite{Cramer2020Criticality}. Inspired by studies of biological neuronal networks~\cite{Beggs2003Avalanches, Beggs2012BeingCritical, AlBeattie2024Criticality, Feketa2022Structural} ,these investigations explore whether operation near a dynamical phase transition enhances stimulus sensitivity, dynamic range, and information-processing capabilities. This regime is often associated with the edge of chaos, linking neuronal dynamics to the theoretical framework of phase transitions and critical phenomena in statistical physics. Against this background, how can these developments be exploited to realize electronic networks capable of growth and structural evolution? 
The above-mentioned nanoscale networks and liquid-based material systems offer opportunities for physical growth through material incorporation in response to external stimuli, potentially emulating fundamental aspects of biological neuronal development.
A complementary mechanism involves nanoscale networks comprising initially inactive, high-resistance memristive interconnections. Locally generated electrical spikes could progressively increase their conductance, thereby extending the effective network connectivity and modifying its collective dynamics.
This mechanism constitutes activity-dependent functional growth without additional material incorporation. Both physical and functional growth may thus contribute to the emergence of increasingly complex information-processing architectures.
A central research question is how physical mechanisms, local adaptation rules, and boundary conditions can ensure that network growth enhances information-processing performance. Increased connectivity alone does not necessarily improve computational capabilities. Instead, the interplay between network topology, local plasticity, collective dynamics, and environmental stimuli is likely to be decisive.
Biological mechanisms, including homeostatic regulation, activity-dependent synaptic plasticity, and the emergence of functionally advantageous network topologies, may provide guiding principles.
Ultimately, integrating physical growth, local learning, and self-organized network evolution could establish a new paradigm in neuromorphic engineering. Rather than relying on predefined hardware architectures, such systems could progressively develop their physical and functional connectivity through environmental interaction. The ontogenetic development of biological nervous systems may thus provide a conceptual blueprint for a fundamentally different class of adaptive electronic information-processing systems. 
Owing to the learning processes occurring during the growth of electronic systems, such information-processing architectures could operate independently of external servers and cloud-based infrastructures. This intrinsic autonomy offers significant advantages in terms of data security and privacy, as no external data exchange would be required. Particularly in autonomous vehicles and robotic systems, this capability could represent a substantial advantage over contemporary AI-based architectures that rely on external computational resources.
Furthermore, growing electronic circuits could open new avenues in biomedical engineering, particularly in the development of neural prostheses. Following traumatic brain injuries, such adaptive electronic systems could potentially facilitate the formation of artificial neuronal connections, thereby supporting the restoration of impaired neural pathways and neurological functions.

\subsection{Future work}
Future work could extend the present results in several directions. A first axis consists of making the model more biologically plausible. Neuronal migration, which is present in mammals~\cite{zubler_framework_2009} as well as in cnidarians~\cite{keramidioti_new_2023}, could be taken into account. More realistic neuronal activity dynamics, for example governed by synaptically coupled single- or multi-compartmental neurons models, could also be included. In particular, activity in the present model is driven by the external input; including spontaneous activity would allow one to study whether modules can also arise from the network dynamics itself. A second axis consists of adapting the model to concrete biological scenarios, for example modeling growth and function of cnidarian neuronal networks~\cite{weissbourd_genetically_2021}. In this direction, the networks could be adapted to subserve a certain function, like in applications using biologically-inspired reservoir computing~\cite{damicelli_brain_2022, hadaeghi_controlling_2026}. Finally, it would be desirable to ease some of the restrictions, especially those concerning the putative hub neurons in Model B. However, given the myriad number of mechanisms across many scales that are present during the development of BNNs~\cite{hiesinger_self-assembling_2021}, we are confident that reducing the complexity of our model algorithms would result in a many undesired features as described in the paragraphs above. Therefore, our models are minimal in the sense that further reducing their complexity would come at the cost of decreased model realism.

\begin{acknowledgments}
Funded by the Deutsche Forschungsgemeinschaft (DFG, German Research Foundation) - Project-ID 434434223 - SFB 1461. We thank Claus C. Hilgetag for helpful comments and valuable suggestions. The AI models ChatGPT (OpenAI) and Claude (Anthropic) assisted with literature search and language editing and suggested text corrections; their use in the research itself is described in Appendix~\ref{sec:ai_tools}.
\end{acknowledgments}

S.G. and W.B. conceptualized the work, S.G. curated and investigated the data, S.G. conducted the simulations, W.B. supervised the work, H.K. acquired funding and all authors wrote the manuscript.

\section{Data Availability Statement}
The data that support the findings of this study were generated by numerical simulations. The source code and parameters used to generate the simulations are publicly available on Zenodo~\cite{goetz_zenodo_2026}.

\appendix



\section{Detailed mathematical description of Model A}
\label{sec:code_walkthrough_egn}

This section summarises the implementation of Model A from top to bottom.
The class implements a growing, spatially embedded network with (i) binary activity dynamics, (ii) Hebbian
plasticity, (iii) correlation-based module detection, (iv) an adaptive mixture of continuous and structured
connectivity, and (v) activity-gated growth and pruning.

\subsection{Initialisation (\texttt{\_\_init\_\_})}

The constructor sets the network size, geometry, plasticity parameters, growth gate parameters, and
module-detection settings.

\paragraph{Core sizes and geometry.}
\texttt{n\_init} defines the initial number of neurons $N(0)$ and \texttt{input\_dim} defines the input
dimension $D$ (the first $D$ neurons correspond to input coordinates).
The initial neurons are placed equidistantly on a circle. Positions are stored in \texttt{self.positions} and are
used to initialise and update the spatial connectivity.

\paragraph{Continuous connectivity scaffold.}
The parameters \texttt{cont\_k\_init} and \texttt{cont\_sigma\_init} control the initial spatial graph:
each node connects to its $k$ nearest neighbours with a Gaussian weight
$\exp(-d^2/(2\sigma^2))$. Newly added neurons use \texttt{cont\_k\_new} and \texttt{cont\_sigma\_new}
for their initial local wiring.

\paragraph{Growth gating (relative-to-baseline).}
Growth is controlled by a \emph{relative elevation} of activity above a slowly adapting baseline:
\texttt{growth\_ema\_beta} sets the fast global activity EMA update rate,
\texttt{growth\_rel\_beta} sets the slow baseline EMA update rate, and \texttt{theta\_rel} sets the
relative threshold.
As long as fewer than two modules exist, growth is decided from the global activity signal; once several modules exist, \texttt{module\_growth\_ema\_beta} sets the rate of a fast activity EMA per module, and growth is decided per module. Selection among eligible modules is influenced by
\texttt{growth\_fairness\_gamma} (down-weights large modules) and \texttt{growth\_exploration\_rho}
(mixes in uniform exploration). The cap \texttt{max\_neurons} limits final size.

\paragraph{Learning and structured connectivity.}
Hebbian learning is controlled by \texttt{eta\_hebb} and weight decay by \texttt{lambda\_decay}.
The class maintains:
\begin{itemize}
    \item \texttt{W\_cont}: continuous (spatial) connectivity,
    \item \texttt{S}: plastic synaptic strengths,
    \item \texttt{W\_str}: structured connectivity derived from \texttt{S} and module labels.
\end{itemize}
A mixing parameter \texttt{alpha} interpolates between \texttt{W\_cont} and \texttt{W\_str}, where
\texttt{alpha\_mode="adaptive"} updates \texttt{alpha} based on how well-separated modules are.

\paragraph{Module detection control.}
Modules are inferred at detection epochs by DBSCAN clustering of activity correlations (see \texttt{\_detect\_modules} and \texttt{\_cluster\_from\_C} below).

\subsection{Utility Functions}

\paragraph{\texttt{\_remap\_labels}.}
Clustering algorithms may return arbitrary integer labels; this helper remaps them to $\{0,\dots,K-1\}$.

\paragraph{\texttt{\_init\_continuous\_connectivity}.}
Constructs the continuous geometric scaffold $W^{\mathrm{cont}}\in\mathbb{R}^{N\times N}$ from the neuron
positions $\{x_i\}_{i=1}^N\subset\mathbb{R}^2$. Let
\[
d_{ij}=\lVert x_i-x_j\rVert_2
\]
denote the Euclidean distance and let $\mathcal{N}_k(i)$ be the set of the $k$ nearest neighbours of neuron
$i$ (excluding $i$). The initial directed weight matrix is defined by
\[
W^{\mathrm{cont}}_{ij} \;=\;
\begin{cases}
\exp\!\left(-\dfrac{d_{ij}^2}{2\sigma^2}\right), & j\in\mathcal{N}_k(i),\\[6pt]
0, & \text{otherwise},
\end{cases}
\]
where $\sigma=\texttt{cont\_sigma\_init}$ (or $\texttt{cont\_sigma\_new}$ for new neurons). Finally, the matrix
is symmetrised to obtain an undirected weighted scaffold,
\[
W^{\mathrm{cont}} \;\leftarrow\; \frac{1}{2}\Bigl(W^{\mathrm{cont}} + (W^{\mathrm{cont}})^\top\Bigr),
\]
ensuring $W^{\mathrm{cont}}_{ij}=W^{\mathrm{cont}}_{ji}$.

\subsection{Activity Dynamics and Plasticity}

\paragraph{\texttt{\_compute\_stimulus\_activity}.}
Given a raw stimulus $s^{\mathrm{raw}}\in\mathbb{R}^{|s|}$, the method computes a binary activity vector
$a\in\{0,1\}^{N}$ (with $N=\texttt{n\_neurons}$ and $D=\texttt{input\_dim}$) using an effective recurrent
connectivity
\[
W \;=\; (1-\alpha)\,W^{\mathrm{cont}} + \alpha\,W^{\mathrm{str}},
\qquad \alpha\in[0,1].
\]

Stimulus embedding + module-echo:
First, the stimulus is embedded into the network as a vector $\mathrm{stim}\in\mathbb{R}^{N}$:
\[
\mathrm{stim}_i \;=\;
\begin{cases}
s^{\mathrm{raw}}_i, & 1\le i \le n_{\mathrm{in}},\\
0, & i>n_{\mathrm{in}},
\end{cases}
\qquad
n_{\mathrm{in}}=\min(|s|,D,N).
\]
Thus only the first $D$ neurons (``input layer'') can receive direct drive.
To prevent newly grown neurons ($i>D$) from staying silent, a \emph{module-echo} can be applied when
module labels $m_i\in\{0,\dots,M-1\}$ are available. Let
\[
\mathcal{I}_k \;=\; \{\,j\in\{1,\dots,n_{\mathrm{in}}\}: m_j = k\,\}
\]
be the set of input-layer indices belonging to module $k$. Define the module mean stimulus
\[
\mu_k \;=\;
\begin{cases}
\dfrac{1}{|\mathcal{I}_k|}\sum_{j\in\mathcal{I}_k}\mathrm{stim}_j, & |\mathcal{I}_k|>0,\\[8pt]
0, & |\mathcal{I}_k|=0,
\end{cases}
\]
and overwrite the stimulus for grown neurons ($i>D$) by
\[
\mathrm{stim}_i \;\leftarrow\; \eta_{\mathrm{echo}}\,\mu_{m_i},
\qquad i>D.
\]
Hence a grown neuron inherits a weaker copy of the mean stimulus of its module.

Provisional feedforward spikes:
The stimulus is first thresholded to yield a provisional activity vector
\(a^{(0)}\in\{0,1\}^N\):
\[
v^{(0)} \;=\; \mathrm{stim}, 
\qquad
a^{(0)}_i \;=\; \mathbf{1}\{v^{(0)}_i>\theta_1\}.
\]

Degree-normalised recurrent correction and final threshold:
The recurrent input is computed from the provisional activity and normalised by the weighted out-degree
of each neuron:
\[
d_i \;=\; \sum_{j=1}^{N} W_{ij} + \varepsilon,
\qquad
I^{\mathrm{rec}}_i \;=\; \frac{(W a^{(0)})_i}{d_i}
\;=\; \frac{\sum_{j=1}^{N} W_{ij}\,a^{(0)}_j}{\sum_{j=1}^{N} W_{ij} + \varepsilon},
\]
where \(\varepsilon>0\) avoids division by zero.
The final membrane proxy combines the direct stimulus and recurrent input,
\[
v \;=\; \beta\,\mathrm{stim} + \gamma\,I^{\mathrm{rec}},
\]
and the output activity is obtained by thresholding,
\[
a_i \;=\; \mathbf{1}\{v_i>\theta_2\}.
\]
Here, \(\theta_1\) controls provisional stimulus-driven activation, \(\beta\) and
\(\gamma\) set the relative weights of direct and recurrent drive, and \(\theta_2\)
sets the final activity threshold.

Degree normalisation prevents high-degree neurons from accumulating disproportionately large recurrent drive, while the module-echo provides a controlled stimulus pathway to grown neurons so
they can be recruited when their module is stimulated, without making activity globally dense.

\paragraph{\texttt{\_hebbian\_update}.}
Given the binary activity vector $a(t)\in\{0,1\}^{N(t)}$, synaptic strengths are updated by a Hebbian
outer-product rule with global decay:
\begin{equation}
S(t+1)
=
S(t)+\eta_{\mathrm{hebb}}\,a(t)a(t)^\top-\lambda_{\mathrm{decay}}\,S(t)
=
(1-\lambda_{\mathrm{decay}})\,S(t)+\eta_{\mathrm{hebb}}\,a(t)a(t)^\top.
\end{equation}
Equivalently, for each pair $(i,j)$,
\begin{equation}
S_{ij}(t+1)=(1-\lambda_{\mathrm{decay}})\,S_{ij}(t)+\eta_{\mathrm{hebb}}\,a_i(t)a_j(t),
\end{equation}
so $S_{ij}$ increases by $\eta_{\mathrm{hebb}}$ only when $i$ and $j$ co-fire ($a_i=a_j=1$), and otherwise
decays multiplicatively. After the update, values are clipped to keep weights bounded and nonnegative:
\begin{equation}
S_{ij}(t+1)\leftarrow \min\!\bigl(\max(S_{ij}(t+1),0),\,S_{\max}\bigr).
\end{equation}
Finally, synaptic strengths are restricted to the edges of the continuous scaffold,
\begin{equation}
S_{ij}(t+1)\leftarrow S_{ij}(t+1)\,\mathbf{1}\{W^{\mathrm{cont}}_{ij}(t)>0\},
\end{equation}
so that Hebbian learning strengthens only existing connections.
This implements correlation-driven strengthening with homeostatic forgetting, and provides the plastic
substrate from which $W^{\mathrm{str}}$ is derived via module-gating.

\subsection{Growth Signal Tracking and Decisions}

\paragraph{\texttt{\_update\_growth\_emas}}
Let $a(t)\in\{0,1\}^{N(t)}$ denote the activity at epoch $t$ and define the \emph{global mean activity}
\begin{equation}
\bar a(t) \;=\; \frac{1}{N(t)}\sum_{i=1}^{N(t)} a_i(t).
\end{equation}
The model maintains two exponential moving averages (EMAs) of $\bar a(t)$:
a \emph{fast} activity EMA $g_{\mathrm{fast}}(t)$ (stored as \texttt{growth\_ema}) and a \emph{slow} baseline
EMA $g_{\mathrm{base}}(t)$ (stored as \texttt{growth\_baseline\_ema}):
\begin{align}
g_{\mathrm{fast}}(t) &= (1-\beta_g)\,g_{\mathrm{fast}}(t-1) + \beta_g\,\bar a(t),
\qquad \beta_g=\texttt{growth\_ema\_beta},\\
g_{\mathrm{base}}(t) &= (1-\beta_b)\,g_{\mathrm{base}}(t-1) + \beta_b\,\bar a(t),
\qquad \beta_b=\texttt{growth\_rel\_beta}.
\end{align}

A dimensionless \emph{relative global drive} is computed by
\begin{equation}
r_{\mathrm{global}}(t)
\;=\;
\frac{g_{\mathrm{fast}}(t)-g_{\mathrm{base}}(t)}{g_{\mathrm{base}}(t)+\varepsilon},
\qquad \varepsilon>0.
\end{equation}

Here \emph{fast} and \emph{slow} refer to the adaptation timescales induced by the EMA step sizes:
typically $\beta_g>\beta_b$, so $g_{\mathrm{fast}}(t)$ tracks short-term fluctuations in activity,
whereas $g_{\mathrm{base}}(t)$ provides a long-term baseline that changes only under sustained shifts.
Consequently, the difference $g_{\mathrm{fast}}(t)-g_{\mathrm{base}}(t)$ acts as a transient
``activity surge'' signal, and the normalisation by $g_{\mathrm{base}}(t)$ yields a scale-free measure
of how strongly the current activity exceeds the network's typical operating level.

When modules are considered reliable and labels are defined for all neurons,
the same tracking is performed \emph{per module}. Let $m_i(t)\in\{0,\dots,M(t)-1\}$ be module labels and
\[
\mathcal{M}_k(t)=\{\,i:\;m_i(t)=k\,\}, \qquad n_k(t)=|\mathcal{M}_k(t)|.
\]
Define the \emph{module mean activity}
\begin{equation}
\bar a_k(t)
\;=\;
\frac{1}{n_k(t)}\sum_{i\in\mathcal{M}_k(t)} a_i(t)
\qquad (n_k(t)>0).
\end{equation}
Then, for each module $k$, we apply the \emph{same fast/slow EMA construction as above}, but replacing the global mean activity $\bar a(t)$ by the module mean activity $\bar a_k(t)$. This yields module-level fast and baseline traces $g_{\mathrm{fast},k}(t)$ and $g_{\mathrm{base},k}(t)$ (updated with step sizes $\beta_m=\texttt{module\_growth\_ema\_beta}$ and $\beta_b=\texttt{growth\_rel\_beta}$, respectively), and the corresponding \emph{relative module drive}
\[
r_k(t) \;=\; \frac{g_{\mathrm{fast},k}(t)-g_{\mathrm{base},k}(t)}{g_{\mathrm{base},k}(t)+\varepsilon}.
\]
In code, $r_k(t)$ is stored as \texttt{module\_rel\_drive[k]}.

\paragraph{\texttt{\_eligible\_modules\_to\_grow} and \texttt{\_should\_grow}.}
A module is deemed eligible for growth when its relative drive exceeds a threshold
$\theta_{\mathrm{rel}}=\texttt{theta\_rel}$. 
Before a reliable multi-module partition has been detected, the network is 
treated as a single population with label \(0\). In this initial phase, growth 
is enabled when the global relative drive exceeds threshold. Once a reliable 
partition is available, growth becomes module-local: only modules whose relative 
drive exceeds threshold are eligible for neuron addition. 

Let \(M(t)\) be the number of modules detected at epoch \(t\). The eligible
set is then
\[
\mathcal{E}(t)=
\begin{cases}
\{0\}, 
& M(t)< 2\ \text{and}\ r_{\mathrm{global}}(t)>\theta_{\mathrm{rel}},\\[3pt]
\{\,k\in\{0,\dots,M(t)-1\}: r_k(t)>\theta_{\mathrm{rel}}\,\}, 
& M(t)\ge 2,\\[3pt]
\emptyset, 
& \text{otherwise}.
\end{cases}
\]

\texttt{\_should\_grow(epoch)} computes the eligibility set $\mathcal{E}(t)$,
stores it for later use as
\[
\texttt{self.\_eligible\_cache} \leftarrow \mathcal{E}(t),
\]
and returns the growth decision as the indicator of non-emptiness,
\[
\texttt{\_should\_grow}(t)=\mathbf{1}\{\,|\mathcal{E}(t)|>0\,\},
\]
i.e.\ growth is considered exactly when at least one eligible module exists.

\paragraph{\texttt{\_pick\_growth\_module}.}
Whenever a growth check is performed, the model adds \emph{at most one} new neuron.
Thus, if the eligible set $\mathcal{E}(t)\neq\emptyset$, the role of \texttt{\_pick\_growth\_module}
is to choose \emph{one winning module} $K(t)\in\mathcal{E}(t)$ into which this single newborn neuron
will be inserted (via \texttt{\_grow\_strategically}). The choice is stochastic but biased towards
modules that are currently ``above baseline'' while avoiding runaway dominance of already large
modules.

Let $n_k(t)=|\mathcal{M}_k(t)|$ denote the size of module $k$ (number of neurons assigned to it),
and let $r_k(t)$ be the relative module drive (defined previously). We first convert the drive into a
nonnegative ``pressure to grow'' weight
\[
d_k(t)=\max(r_k(t),0),
\]
so that modules with negative relative drive do not gain additional probability mass.
To penalise growth repeatedly concentrating in the largest module, a size-based fairness factor is introduced with exponent
$\gamma=\texttt{growth\_fairness\_gamma}$. The resulting unnormalised score is
\begin{equation}
s_k(t)\;=\;\frac{d_k(t)+\delta}{(n_k(t)+1)^{\gamma}},
\qquad \delta>0 \text{ small (e.g. }10^{-6}\text{)}.
\end{equation}
Hence $s_k(t)$ increases with elevated drive $d_k(t)$ but decreases with module size $n_k(t)$:
even if multiple modules are eligible, the procedure discourages repeatedly selecting the same large module
unless its drive advantage is sufficiently strong.

Normalising the nonnegative scores $s_k(t)$ over the eligible set $\mathcal{E}(t)$ converts them into
selection probabilities (a categorical distribution over the discrete module indices):
\begin{equation}
p_k(t)=\frac{s_k(t)}{\sum_{j\in\mathcal{E}(t)} s_j(t)},
\qquad k\in\mathcal{E}(t),
\end{equation}
so that $p_k(t)\ge 0$ and $\sum_{k\in\mathcal{E}(t)}p_k(t)=1$. To avoid always picking the same
high-scoring module, an exploration term is mixed in: with probability
$\rho=\texttt{growth\_exploration\_rho}$ the model chooses uniformly among eligible modules, otherwise
it follows $p_k(t)$:
\begin{equation}
p_k^{\mathrm{final}}(t)
\;=\;
(1-\rho)\,p_k(t) \;+\; \rho\,\frac{1}{|\mathcal{E}(t)|},
\qquad k\in\mathcal{E}(t).
\end{equation}
Finally, exactly one ``winning'' module is sampled via a weighted random draw
\[
K(t)\sim \mathrm{Categorical}\!\bigl(p^{\mathrm{final}}(t)\bigr),
\]
meaning $\mathcal{P}[K(t)=k]=p_k^{\mathrm{final}}(t)$ for each $k\in\mathcal{E}(t)$.
In summary, \texttt{\_pick\_growth\_module} selects exactly one target module per growth event,
balancing (i) exploitation of elevated relative drive, (ii) fairness against large-module dominance,
and (iii) occasional exploration among eligible modules.

\subsection{Detecting Modules}

\paragraph{\texttt{\_detect\_modules}.}
Module detection is executed at user-specified detection epochs using correlation structure computed on a
sliding history window of length $H$.

Let the recent activity history be stacked as
\[
A^{\mathrm{hist}}(t)\in\mathbb{R}^{H\times N(t)},
\qquad
A^{\mathrm{hist}}_{h,:}(t)=a(t_h)^\top,
\]
where older activity vectors are padded with zeros for neurons that did not yet exist at time $t_h$.
The neuron--neuron correlation matrix is
\[
C^{\mathrm{act}}(t)=\mathrm{corr}\!\bigl((A^{\mathrm{hist}}(t))^\top\bigr)\in[-1,1]^{N(t)\times N(t)}.
\]
The clustering routine $\mathcal{C}$ (DBSCAN, see \texttt{\_cluster\_from\_C}) is applied to $C^{\mathrm{act}}(t)$ to obtain the module labels
$m_i(t)\in\{0,\dots,M(t)-1\}$. Degenerate partitions with $M(t)\le 1$ are rejected (i.e.\ the previous
assignment is kept). After any successful detection, labels are remapped to a contiguous range
$0,\dots,M(t)-1$ and $W^{\mathrm{str}}(t)$ is rebuilt immediately.

\paragraph{\texttt{\_cluster\_from\_C}.}
\texttt{\_cluster\_from\_C} applies DBSCAN to the distance matrix $1-C$ for a range of $\varepsilon$, keeps the partition with the highest silhouette score, and assigns noise points to the nearest cluster.

\subsection{Structured Connectivity and Adaptive Mixing}

\paragraph{\texttt{\_update\_structured\_connectivity}.}
Given synaptic strengths $S(t)\in\mathbb{R}^{N(t)\times N(t)}$ and module labels
$m_i(t)\in\{0,\dots,M(t)-1\}$,
the structured connectivity is rebuilt by a simple within-/between-module gain:
\begin{equation}
W^{\mathrm{str}}_{ij}(t)
=
\begin{cases}
w_{\mathrm{in}}\,S_{ij}(t), & m_i(t)=m_j(t),\\
w_{\mathrm{out}}\,S_{ij}(t), & m_i(t)\neq m_j(t),
\end{cases}
\qquad w_{\mathrm{in}}>w_{\mathrm{out}}\ge 0.
\end{equation}
The effective recurrent matrix used in the forward pass is then the convex mixture
\begin{equation}
W(t) \;=\; (1-\alpha(t))\,W^{\mathrm{cont}}(t) \;+\; \alpha(t)\,W^{\mathrm{str}}(t),
\qquad \alpha(t)\in[0,1],
\end{equation}
so increasing $\alpha(t)$ explicitly shifts recurrence from the geometric scaffold toward module-gated coupling.

\paragraph{\texttt{\_update\_alpha\_adaptive}.}
To adapt $\alpha(t)$, the method estimates how strongly modules are separated in correlation space.
Let $C(t)$ be the correlation matrix computed from the activity history. For each module $k$ with index set
$\mathcal{M}_k(t)=\{i:\,m_i(t)=k\}$, define mean within-module and between-module correlations by
\begin{equation}
\mu_{\mathrm{within}}(t) \;\approx\; \frac{1}{M(t)}\sum_{k=1}^{M(t)} \frac{1}{|\mathcal{M}_k(t)|^2}
\sum_{i,j\in\mathcal{M}_k(t)} C_{ij}(t),
\end{equation}
\begin{equation}
\mu_{\mathrm{between}}(t) \;\approx\; \frac{1}{M(t)}\sum_{k=1}^{M(t)} \frac{1}{|\mathcal{M}_k(t)|\,|\mathcal{M}_k^c(t)|}
\sum_{\substack{i\in\mathcal{M}_k(t)\\ j\notin\mathcal{M}_k(t)}} C_{ij}(t),
\end{equation}
and the separation signal
\begin{equation}
\Delta_{\mathrm{mod}}(t) \;=\; \mu_{\mathrm{within}}(t) - \mu_{\mathrm{between}}(t),
\qquad \tilde\Delta_{\mathrm{mod}}(t)=\mathrm{clip}\!\bigl(\Delta_{\mathrm{mod}}(t),0,1\bigr).
\end{equation}

This is mapped to a bounded target mixing coefficient
\begin{equation}
\alpha^\star(t)
=
\alpha_{\min}
+
(\alpha_{\max}-\alpha_{\min})\,\tilde\Delta_{\mathrm{mod}}(t),
\qquad
\alpha^\star(t)\in[\alpha_{\min},\alpha_{\max}],
\end{equation}
and $\alpha(t)$ is updated by exponential smoothing,
\begin{equation}
\alpha(t{+}1)
=
(1-\lambda_\alpha)\,\alpha(t)
+
\lambda_\alpha\,\alpha^\star(t),
\qquad
0<\lambda_\alpha<1.
\end{equation}
Hence, when within-module correlations exceed between-module correlations,
$\alpha(t)$ moves toward larger values and the effective connectivity $W(t)$
places more weight on the structured, module-amplified term
$W^{\mathrm{str}}(t)$.

\subsection{Growth and Pruning}

\paragraph{\texttt{\_grow\_strategically}.}
Given a selected target module $k=K(t)$ with index set $\mathcal{M}_k(t)=\{i:\,m_i(t)=k\}$, the method adds
one neuron $n=N(t)+1$ and assigns it the label $m_n(t^+)=k$. Its position is sampled near the module centroid,
\begin{equation}
x_n \;=\; \frac{1}{|\mathcal{M}_k(t)|}\sum_{i\in\mathcal{M}_k(t)} x_i \;+\; \xi,
\qquad \xi\sim\mathcal{N}(0,\sigma_{\text{pos}}^2 I),
\end{equation}
and all state matrices are expanded from $N(t)\times N(t)$ to $N(t^+)\times N(t^+)$.
The newborn neuron is then integrated into the geometric scaffold by connecting it to its
$K_{\text{new}}=\texttt{cont\_k\_new}$ nearest spatial neighbours
$\mathcal{N}_{K_{\text{new}}}(n)$ with Gaussian distance weights
\begin{equation}
W^{\mathrm{cont}}_{n j}(t^+) \;=\; W^{\mathrm{cont}}_{j n}(t^+) \;=\;
\exp\!\left(-\frac{\|x_n-x_j\|_2^2}{2\sigma_{\text{new}}^2}\right),
\qquad j\in \mathcal{N}_{K_{\text{new}}}(n),
\end{equation}
(using $\sigma_{\text{new}}=\texttt{cont\_sigma\_new}$). The corresponding synaptic strengths are initialised to a small constant,
e.g.\ $S_{nj}(t^+)=S_{jn}(t^+)=s_{\text{new}}$, so the neuron is immediately structurally coupled to its local neighbourhood.

\paragraph{\texttt{\_prune\_weak\_connections}.}
Let
\[
\mathcal{E}_{\mathrm{out}}(t)=\{(i,j):\,W^{\mathrm{cont}}_{ij}(t)>0,\ m_i(t)\neq m_j(t),\ m_i(t),m_j(t)\ge 0\}
\]
be the scaffold edges between different modules (connector hubs excluded) and $\tau_{\text{prune}}$ (\texttt{prune\_s\_threshold}) the pruning threshold. For every pair of modules, the $k_{\text{keep}}$ (\texttt{prune\_keep\_per\_pair}) edges in $\mathcal{E}_{\mathrm{out}}(t)$ with the largest effective weight $W_{\mathrm{eff},ij}(t)$ are kept. Every other edge with weak synaptic strength ($S_{ij}(t)<\tau_{\text{prune}}$) is removed and the corresponding synaptic strength is down-scaled,
\begin{equation}
W^{\mathrm{cont}}_{ij}(t^+) \leftarrow 0,\quad W^{\mathrm{cont}}_{ji}(t^+) \leftarrow 0,\qquad
S_{ij}(t^+) \leftarrow \tfrac{1}{2}S_{ij}(t),\quad S_{ji}(t^+) \leftarrow \tfrac{1}{2}S_{ji}(t),
\end{equation}
unless this would leave neuron $i$ or $j$ with fewer than $d_{\min}$ (\texttt{prune\_min\_degree}) scaffold edges. Since $S_{ij}$ decays unless $i$ and $j$ are coactive, this selectively suppresses rarely used inter-module connections and thus sharpens modular separation over time.

\subsection{Training Loop (\texttt{train})}

The \texttt{train} method defines the simulation chronology per epoch:
\begin{enumerate}
    \item \textbf{Activity:} compute binary activity via \texttt{\_compute\_stimulus\_activity}.
    \item \textbf{Growth signals:} update EMAs and store mean activity.
    \item \textbf{Histories:} append stimulus/activity to sliding windows.
    \item \textbf{Plasticity:} update \texttt{S} using \texttt{\_hebbian\_update}.
    \item \textbf{Structured connectivity tracking:} if $\alpha>0$, refresh \texttt{W\_str} on non-detection
    epochs so that \texttt{W\_str} stays consistent with the continuously changing \texttt{S}.
    \item \textbf{Module detection:} at scheduled epochs, call \texttt{\_detect\_modules} and optionally update
    $\alpha$ via \texttt{\_update\_alpha\_adaptive}.
    \item \textbf{Growth:} every 10 epochs, if \texttt{\_should\_grow} is true, pick a module and add a neuron
    via \texttt{\_grow\_strategically}.
    \item \textbf{Pruning:} every 20 epochs, prune weak inter-module links via \texttt{\_prune\_weak\_connections}.
    \item \textbf{Metrics:} every 100 epochs, record graph metric.
\end{enumerate}

\section{Simulation-Chronological Model Description of model A}
\label{sec:simulation_chronological}
This appendix summarizes the operations performed during one training epoch.
Detailed definitions of the individual update rules are given in Appendix~\ref{sec:code_walkthrough_egn}.

\begin{enumerate}
    \item \textbf{Stimulus embedding and module echo.}
    At each epoch $t$, the model receives a raw stimulus
$s^{\mathrm{raw}}(t)\in\mathbb{R}^{D}$ which is embedded into the current neuron population as a
    feedforward drive $\tilde s(t)\in\mathbb{R}^{N(t)}$. Input-layer neurons
    receive the raw stimulus directly, while grown neurons receive a weak
    module-specific echo:
    \[
        \tilde s_i(t)
        =
        \begin{cases}
            s^{\mathrm{raw}}_i(t), & 1\le i\le \min(D,N(t)),\\[3pt]
            \eta_{\mathrm{echo}}\,\mu_{m_i(t)}(t), & i>D.
        \end{cases}
    \]

   \item \textbf{Activity update.}
    A provisional activity vector is obtained by feedforward thresholding.
    Recurrent input is then computed using the current effective connectivity,
    and the final activity is obtained by a second threshold:
    \[
        a_i(t)
        =
        \mathbf{1}\left\{
        \beta\,\tilde s_i(t)
        +
        \gamma\,I^{\mathrm{rec}}_i(t)
        >
        \theta_2
        \right\}.
    \]

    \item \textbf{Growth-signal update.}
    Global and module-wise activity statistics are updated by exponential moving
    averages and compared with slower baselines. For module $k$, the relative
    drive is
    \[
        r_k(t)
        =
        \frac{
        g_{\mathrm{fast},k}(t)-g_{\mathrm{base},k}(t)
        }{
        g_{\mathrm{base},k}(t)+\varepsilon
        }.
    \]
    Modules with relative drive above threshold become eligible for growth.

    \item \textbf{History update and Hebbian learning.}
    The current stimulus and activity vectors are appended to the sliding history
    windows. Synaptic strengths on scaffold edges are updated by Hebbian co-activation with decay:
    \[
        S_{ij}(t+1)
        =
        S_{ij}(t)
        +
        \eta_{\mathrm{hebb}}\,a_i(t)a_j(t)
        -
        \lambda_{\mathrm{decay}}S_{ij}(t).
    \]

    \item \textbf{Structured connectivity update.}
    Module labels are used to reweight synaptic strengths. Synapses within the
    same module receive a larger gain than synapses between different modules:
    \[
        W^{\mathrm{str}}_{ij}(t)
        =
        \begin{cases}
            w_{\mathrm{in}}S_{ij}(t), & m_i(t)=m_j(t),\\
            w_{\mathrm{out}}S_{ij}(t), & m_i(t)\neq m_j(t),
        \end{cases}
        \qquad
        w_{\mathrm{in}}>w_{\mathrm{out}}.
    \]

    \item \textbf{Module detection at detection epochs.}
    At detection epochs, modules are re-estimated from recent activity correlations.
    The clustering routine is applied to a
    correlation matrix of the form
    \[
        C(t)
        =
        \mathrm{corr}\!\left((X^{\mathrm{hist}}(t))^\top\right),
    \]
    where $X^{\mathrm{hist}}(t)=A^{\mathrm{hist}}(t)$ is the activity history.
    Successful detections are remapped to contiguous labels, and
    $W^{\mathrm{str}}(t)$ is rebuilt.

    \item \textbf{Adaptive hybridization.}
    After successful module detection, the model may adapt the mixing parameter
    by comparing mean within-module and between-module correlations:
    \[
        \Delta_{\mathrm{mod}}(t)
        =
        \mu_{\mathrm{within}}(t)
        -
        \mu_{\mathrm{between}}(t).
    \]
    The resulting target value $\alpha^\star(t)$ is approached gradually by
    exponential smoothing,
    \[\alpha(t+1)
=
(1-\lambda_\alpha)\alpha(t)
+
\lambda_\alpha\alpha^\star(t).
    \]

    \item \textbf{Growth.}
    At growth-check intervals, eligible modules are assigned growth scores that
    increase with relative drive and decrease with module size:
    \[
        s_k(t)
        =
        \frac{\max(r_k(t),0)+\delta}{(n_k(t)+1)^{\gamma}}.
    \]
    These scores are normalized into selection probabilities, mixed with a small
    exploration term, and exactly one target module is sampled. A single new
    neuron is then inserted near the selected module centroid.

    \item \textbf{Pruning.}
    At pruning intervals, weak inter-module connections are suppressed. If
    $m_i(t)\neq m_j(t)$ and $S_{ij}(t)<\tau_{\mathrm{prune}}$, then
    \[
        W^{\mathrm{cont}}_{ij}(t+1)=0,
        \qquad
        S_{ij}(t+1)=\frac{1}{2}S_{ij}(t).
    \]
    This removes rarely used scaffold edges between modules and down-scales
    the corresponding synaptic strengths. A few edges between each pair of modules and a minimal number of edges per neuron are always kept.
\end{enumerate}

Thus, in each epoch the model (i) embeds the stimulus, (ii) computes activity via
feedforward thresholding plus degree-normalized recurrence, (iii) updates
synaptic strengths by Hebbian plasticity with decay, (iv) keeps $W^{\mathrm{str}}$
synchronized with the current $S(t)$ and module labels, (v) periodically updates
modules and $\alpha(t)$ at detection epochs, (vi) conditionally grows the
network by adding locally wired neurons to eligible modules, and (vii) prunes
weak inter-module edges.

\section{Technicalities}
\label{sec:technicalities}
\subsection{Network visualization}
All network visualizations are generated using the helper function

\texttt{save\_network\_with\_colored\_module\_bars}.
The \emph{left panel} shows the network as a graph in which nodes correspond to neurons.
An undirected edge between two nodes is drawn if the effective synaptic weight between them exceeds a
fixed visualization threshold; weaker connections are omitted to avoid visual clutter.
Node colors indicate module membership as determined by the most recent module-detection step.
For visualization, nodes are positioned using a force-directed
(\texttt{spring}) layout, which highlights the connectivity structure of the
network.
The \emph{right panel} displays a bar chart of module sizes, using the same color assignment as the network
plot to allow direct correspondence between structural modules and their relative population sizes.
To improve visual stability across snapshots, module colors are assigned according to descending module
size (Model A) or module position (Model B) rather than raw module identifiers.
Importantly, these visualizations are purely descriptive: they do not affect learning, growth, or module
assignment, but provide complementary views of connectivity and module-size structure.

\paragraph{Force-directed (spring) layout.}
The spring layout is a force-directed graph embedding based on the
Fruchterman--Reingold algorithm~\cite{fruchterman_graph_1991}. Each neuron \(i\) is assigned a position
\(x_i \in \mathbb{R}^2\), and positions are updated iteratively by simulating
physical forces. All pairs of nodes exert a repulsive force,
\[
F_{\mathrm{rep}}(i,j)
\;\propto\;
-\,\frac{k^2}{\|x_i - x_j\|}\,
\frac{x_i - x_j}{\|x_i - x_j\|},
\]
which prevents node overlap and spreads the graph. In contrast, pairs of nodes
connected by an edge \((i,j)\) experience an attractive force,
\[
F_{\mathrm{att}}(i,j)
\;\propto\;
\frac{\|x_i - x_j\|^2}{k}\,
\frac{x_j - x_i}{\|x_j - x_i\|},
\]
which pulls connected neurons closer together. The parameter \(k\) sets a
characteristic length scale, typically proportional to \(\sqrt{\text{area}/N}\),
and a cooling schedule gradually reduces update magnitudes to ensure convergence.

In our visualizations, edges are defined by thresholding the effective
connectivity matrix,
\[
A_{ij} = \mathbf{1}\!\left\{ W_{\mathrm{eff},ij}(t) > \tau \right\},
\]
so only sufficiently strong connections generate attractive forces. Importantly,
the spring layout depends solely on this structural adjacency \(A\) and is
agnostic to the correlation matrix used for module detection. Consequently,
neurons belonging to the same functional module (defined by correlated activity) need not appear spatially clustered in the spring
embedding.

\subsection{Data}

Training data were generated using a clustered input ensemble. The function

\texttt{generate\_clustered\_patterns} constructs
$n_{\mathrm{clusters}}$ prototype patterns
\[
    p^{(c)}\in\mathbb{R}^{N_{\mathrm{in}}},
    \qquad c=1,\dots,n_{\mathrm{clusters}},
\]
by partitioning the $N_{\mathrm{in}}$ input neurons into
$n_{\mathrm{clusters}}$ contiguous groups $\mathcal{B}_c$. Each prototype
preferentially activates one group, while all other input components remain
inactive.

For each prototype, the active group is assigned a stimulus amplitude. This
amplitude is constant within the active group,
\[
    p^{(c)}_i
    =
    \begin{cases}
        A_{\mathrm{stim}}, & i\in \mathcal{B}_c,\\
        0, & i\notin \mathcal{B}_c.
    \end{cases}
\]

A dataset is formed by sampling cluster indices $c_\mu$ uniformly and adding
small independent noise:
\[
    s^{(\mu)}
    =
    p^{(c_\mu)}
    +
    \varepsilon^{(\mu)},
    \qquad
    \varepsilon^{(\mu)}_i
    \sim
    \mathcal{U}(0,\varepsilon_{\mathrm{noise}}).
\]
Thus, each input sample preferentially activates one localized group of input
neurons. The parameters $A_{\mathrm{stim}}$ and
$\varepsilon_{\mathrm{noise}}$ control the stimulus amplitude and the noise level, respectively. The results do not depend on the amplitude being constant within the active group.

\subsection{Use of AI tools}
\label{sec:ai_tools}
AI models were used as tools in this work. From October 2025 to June 2026, ChatGPT models of the GPT-5 series (OpenAI) and the models Claude Sonnet 4.5--4.6 and Claude Opus 4.1--4.8 (Anthropic) assisted with writing and debugging the simulation code. For the revision, Claude Opus 5.5 checked the code against the model description, reran the simulations, and ran the plotting scripts that produce the figures. The authors defined all tasks and reviewed and approved all resulting code, figures, and text.

\bibliography{apssamp}

\end{document}